%% file: main.tex
\documentclass[11pt,a4paper]{article}

\newif\ifpgfpictures
\pgfpicturestrue

\title{Non-Clairvoyant Scheduling with Lossy Preemption}
\author{%
    Sven~Jäger\thanks{Technische Universität Berlin, Institute of Mathematics, Sekr.\ MA 5-2, Straße des 17. Juni 135, 10623 Berlin, Germany; \texttt{\{jaeger,klimm\}@math.tu-berlin.de}}~\orcidlink{0000-0002-7003-1430}
    \and Max~Klimm\footnotemark[1]~\orcidlink{0000-0002-9061-2267}
    \and Maximilian~Schicker\thanks{Zuse Institute Berlin, Applied Optimization Department, Takustra{\ss}e 7, 14195 Berlin, Germany; \texttt{schicker@zib.de}}~\orcidlink{0009-0008-8939-7791}
    \and Philipp~Warode\thanks{Humboldt-Universität zu Berlin, School of Business and Economics,  Unter den Linden 6, 10099 Berlin, Germany; \texttt{philipp.warode@hu-berlin.de}}~\orcidlink{0000-0002-2878-6872}%
}
\date{}

\newif\ifhidecomments
\hidecommentsfalse

\input{setup}
\input{makros}

\graphicspath{{figures/}}

\begin{document}

\maketitle

\begin{abstract}
 We consider minimizing the weighted $k$-norm of completion times on a single machine in a non-clairvoyant setting, where job processing times are unknown in advance. Since no non-preemptive algorithm is competitive in this setting, jobs are typically allowed to be preempted and resumed. However, such switches may incur overhead. We study a model of \emph{lossy preemption} in which resuming a job requires $1-\gamma$ times the progress previously made on that job, for a recall factor $\gamma\in[0,1]$. This model interpolates between lossless preemption ($\gamma=1$) and kill-and-restart scheduling ($\gamma=0$).
 For every combination of $k$ and $\gamma$, we establish upper and lower bounds on the competitive ratio of deterministic non-clairvoyant algorithms. For $\gamma<1$, our upper bounds are achieved by a natural scaling algorithm. For $\gamma=1$, our lower bound matches the known upper bound for the round-robin algorithm of Moseley and Vardi (2022). We further show that randomization improves the upper bound when $\gamma<1$.
 For total weighted completion time, we refine the analyses of both the deterministic and randomized algorithms and determine their exact competitive ratios for every $\gamma\in[0,1)$, generalizing the kill-and-restart analysis of Jäger et al.~(2025). Finally, we develop a randomized non-migratory algorithm for total weighted completion times on identical parallel machines and analyze its competitive ratio. For $\gamma=0$ it achieves ratio $4.547$, improving the previously known ratio $9.899$, which applied to unweighted jobs with migration.
\end{abstract}

\paragraph*{Acknowledgments}
The first, second and fourth author were funded by the Deutsche For\-schungs\-gemeinschaft (DFG, German Research
Foundation) under Germany's Excellence Strategy – The Berlin Mathematics
Research Center MATH+ (EXC-2046/1, EXC-2046/2, project ID: 390685689).
The third author's work for this article has been conducted in the Research Campus MODAL funded by the German Federal Ministry of Research, Technology and Space (BMFTR) (fund numbers 05M20ZBM, 05M2025).

\section{Introduction}
The trade-off between focused sequential processing and multitasking is a concern in both everyday life and scheduling theory.
Anecdotal evidence suggests that multitasking reduces productivity because frequent task switches incur efficiency losses and other overheads.
Accordingly, the time-management literature recommends completing tasks sequentially~\cite{crenshaw2021myth}.
Beyond its psychological appeal, this recommendation is also well justified from the perspective of mathematical optimization.
On a single machine, when task durations are known in advance, the objective of minimizing the sum of completion times weighted by task priorities is attained by the well-known non-preemptive Weighted-Shortest-Processing-Time (WSPT) rule, also known as the Highest-Density-First (HDF) rule~\cite{Smi56}.

The assumption that task durations are known in advance, however, is unrealistic in many common settings.
Time-management advice often recommends planning the workday by selecting and prioritizing tasks and deciding when to work on them~\cite{ParkeEtAl18}.
Although such planning may be effective for routine tasks with predictable durations, the time required for creative activities, such as theoretical research, can be highly uncertain.
Indeed, even the completion times of project milestones spanning several years may be difficult to predict accurately.
This uncertainty is captured mathematically by non-clairvoyant scheduling, in which task lengths are not known in advance.
Consequently, rules such as WSPT, which rely on this information, cannot be applied.
At the same time, committing to one task until completion is risky, as no non-preemptive strategy can achieve a constant competitive ratio in this setting.

Most competitive analyses of non-clairvoyant scheduling algorithms therefore allow preemption but assume that it is lossless, meaning that switching between tasks causes neither a loss of progress nor any additional delay~\cite{KC03,MPT94}.
Some studies~\cite{BIL26,ECBD03,MPT94} additionally consider the asymptotic number of switches and investigate the trade-off between the achievable competitive ratio and the number of preemptions.
These models, however, do not account for the time spent switching between tasks, during which no progress is made.
The only previous work on non-clairvoyant scheduling that explicitly accounts for such time losses considers kill-and-restart strategies, under which an interrupted job must be restarted from scratch~\cite{JSSgWW25}.
Thus, switching away from a task causes all progress on that task to be lost.

The two extreme assumptions that switching is costless or that it destroys all previous progress are unrealistic in the context of work organization.
In practice, returning to an interrupted task usually takes less time than restarting it from scratch, but the required re-familiarization time tends to increase with the progress already made. This applies, for example, when the current state is compressed and saved and has to be uncompressed and loaded into memory upon resumption, as in LLM inference.
We model this by fixing a factor~$1-\gamma$ and assuming that returning to a task with accumulated progress~$Y$ requires~$(1-\gamma)Y$ units of re-familiarization time, during which no new progress is made.
We call~$\gamma\in[0,1]$ the \emph{recall factor}.
The resulting \emph{lossy preemption} model interpolates between classical lossless preemption~($\gamma=1$) and the kill-and-restart model ($\gamma=0$).

We evaluate schedules using the weighted $k$-norm of completion times.
This objective interpolates between two classical criteria: total weighted completion time for $k=1$ and makespan in the limit $k\to\infty$.

\subsection{Our Results}

\begin{figure}[tb]
 \begin{subfigure}[t]{0.49\linewidth}
  \centering
  \begin{tikzpicture}
   \begin{axis}[
    width=5.4cm,
    height=4cm,
    scale only axis,
    xmin=-0.021,
    xmax=1.104,
    ymin=0.99,
    ymax=8.4,
    axis x line=bottom,
    axis y line=middle,
    axis line style={thick,->},
    tick style={thick},
    xtick={0,0.5,1},
    xticklabels={0,$\nicefrac12$,1},
    ytick={1,2,3,4,5,6,7,8},
    tick label style={font=\footnotesize},
    clip=false
   ]
    \addplot[color2, thick, dashed, smooth, domain=0:0.999, samples=301]
      {lbk(1,x)};
    \addplot[color2, thick, smooth, domain=0:1, samples=301]
      {ubk(1,x)};
    \addplot[color2, only marks, mark=*, mark size=1.6pt]
      coordinates {(1,2)};

    \addplot[color2!60, thick, dashed, smooth, domain=0:0.999, samples=301]
      {lbk(2,x)};
    \addplot[color2!60, thick, smooth, domain=0:1, samples=301]
      {ubk(2,x)};
    \addplot[color2!60, only marks, mark=*, mark size=1.6pt]
      coordinates {(1,{sqrt(3)})};

    \addplot[color2!30, thick, dashed, smooth, domain=0:1, samples=301]
      {2-x};
    \addplot[color2!30, thick, smooth, domain=0:1, samples=301]
      {2-x + 2*sqrt(1-x)};
    \addplot[color2!30, only marks, mark=*, mark size=1.6pt]
      coordinates {(1,1)};

    \node[anchor=west] at (axis cs:1.104,1) {$\gamma$};
    \node[anchor=west] at (axis cs:0,8.4) {competitive ratio};

    \node[anchor=west, font=\scriptsize, color=color2]
      at (rel axis cs:0.73,0.96) {$k=1$};
    \node[anchor=west, font=\scriptsize, color=color2!60]
      at (rel axis cs:0.73,0.90) {$k=2$};
    \node[anchor=west, font=\scriptsize, color=color2!30]
      at (rel axis cs:0.73,0.84) {$k\to\infty$};
   \end{axis}
  \end{tikzpicture}

  \caption{Lower and upper bounds as functions of~$\gamma$.}
  \label{subfig:gamma-slices}
 \end{subfigure}
 \begin{subfigure}[t]{0.49\linewidth}
  \centering
  \begin{tikzpicture}
   \begin{axis}[
    width=5.4cm,
    height=4cm,
    scale only axis,
    xmin=-0.021,
    xmax=1.104,
    ymin=0.99,
    ymax=8.4,
    axis x line=bottom,
    axis y line=middle,
    axis line style={thick,->},
    tick style={thick},
    xtick={0,0.5,1},
    xticklabels={0,$\nicefrac12$,1},
    ytick={1,2,3,4,5,6,7,8},
    tick label style={font=\footnotesize},
    clip=false
   ]
    \addplot[color4, thick, dashed, smooth, domain=0.005:1, samples=301]
      {lbx(0,x)};
    \addplot[color4, thick, smooth, domain=0.005:1, samples=301]
      {ubx(0,x)};
    \addplot[color4, only marks, mark=*, mark options={fill=white}, mark size=1.8pt]
      coordinates {(0,2)};
    \addplot[color4, only marks, mark=*, mark options={fill=white}, mark size=1.8pt]
      coordinates {(0,4)};

    \addplot[color4!60, thick, dashed, smooth, domain=0.005:1, samples=301]
      {lbx(0.5,x)};
    \addplot[color4!60, thick, smooth, domain=0.005:1, samples=301]
      {ubx(0.5,x)};
    \addplot[color4!60, only marks, mark=*, mark options={fill=white}, mark size=1.8pt]
      coordinates {(0,1.5)};
    \addplot[color4!60, only marks, mark=*, mark options={fill=white}, mark size=1.8pt]
      coordinates {(0,{1.5 + sqrt(2)})};

    \addplot[color4!30, thick, dashed, smooth, domain=0.015:1, samples=301]
      {kfacx(x)};
    \addplot[color4!30, thick, smooth, domain=0.015:1, samples=301]
      {kfacx(x)};

    \addplot[only marks, mark=*, mark size=1.8pt]
      coordinates {(0,1)};

    \node[anchor=west] at (axis cs:1.104,1) {$1/k$};
    \node[anchor=west] at (axis cs:0,8.4) {competitive ratio};

    \node[anchor=west, font=\scriptsize, color=color4]
      at (rel axis cs:0.93,0.96) {$\gamma=0$};
    \node[anchor=west, font=\scriptsize, color=color4!60]
      at (rel axis cs:0.93,0.90) {$\gamma=\nicefrac12$};
    \node[anchor=west, font=\scriptsize, color=color4!30]
      at (rel axis cs:0.93,0.84) {$\gamma=1$};
   \end{axis}
  \end{tikzpicture}

  \caption{Lower and upper bounds as functions of~$1/k$. For $\gamma = 1$, both curves coincide.}
  \label{subfig:k-slices}
 \end{subfigure}
 \caption{Lower (dashed) and upper (solid) bounds for deterministic algorithms for the weighted $k$-norm of completion times. In the left panel, filled markers at $\gamma = 1$ indicate the competitive ratio of the weighted round-robin algorithm. In the right panel, open markers at $1/k=0$ indicate the limits of the bounds as $k\to\infty$, while the filled point at $(0,1)$ indicates the trivial competitive ratio for makespan.}
 \label{fig:bounds-panels}
\end{figure}
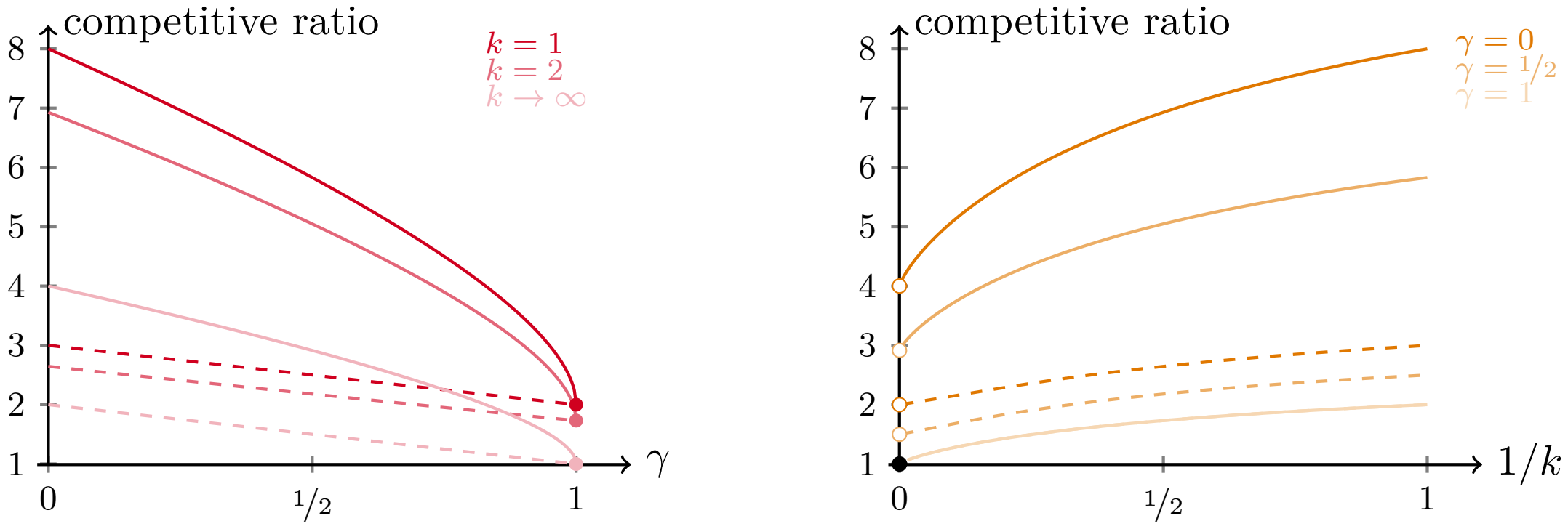

\paragraph{Lower bound.}
For every $k \ge 1$ and $\gamma \in [0,1]$, we prove that the competitive ratio of any deterministic non-clairvoyant algorithm for the $k$-norm of completion times is at least
$\smash{\bigl(\frac{(2-\gamma)^{k+1}-1}{1-\gamma}\bigr)^{\nicefrac 1 k}}$ if $\gamma<1$, and at least $\smash{(k+1)^{\nicefrac 1 k}}$ if $\gamma=1$.
For $\gamma=0$ and $k=1$, it recovers the lower bound of Jäger, Sagnol, Schmidt genannt Waldschmidt, and Warode~\cite{JSSgWW25} for kill-and-restart scheduling and total completion time.
As in their proof, we use an adversary on many initially indistinguishable unit-weight jobs. In order to characterize the algorithm's best possible behavior after an interruption for every $k \ge 1$, we need a new technique. We consider the continuous limit when the individual job sizes go to $0$ and then apply the weighted Chebyshev integral inequality, yielding the result.
The result is proved in \cref{sec:lowerbound} and stated formally in \cref{thm:lower_bound}; the dashed curves in \cref{fig:bounds-panels} illustrate the bound.

\pgfmathdeclarefunction{lbk}{2}{%
 \pgfmathparse{(((2-#2)^(#1+1)-1)/(1-#2))^(1/#1)}%
}
\pgfmathdeclarefunction{ubk}{2}{%
 \pgfmathparse{(#1+1)^(1/#1) * (2-#2 + 2*sqrt(1-#2))}%
}
\pgfmathdeclarefunction{kfacx}{1}{%
 \pgfmathparse{(1 + 1/#1)^(#1)}%
}
\pgfmathdeclarefunction{lbx}{2}{%
 \pgfmathparse{(((2-#1)^(1/#2 + 1)-1)/(1-#1))^(#2)}%
}
\pgfmathdeclarefunction{ubx}{2}{%
 \pgfmathparse{(1 + 1/#2)^(#2) * (2-#1 + 2*sqrt(1-#1))}%
}

\pgfmathdeclarefunction{Arndgen}{2}{%
 \pgfmathparse{(((#2+1)/#2)*((#1^#2-1)/ln(#1)))^(1/#2)}%
}%
\pgfmathdeclarefunction{Mrndgen}{2}{%
 \pgfmathparse{(#1-1)*(#1^(#2-1)/(#1^#2-1)-1/(#2*#1*ln(#1)))}%
}%
\pgfmathdeclarefunction{gamrndgen}{2}{%
 \pgfmathparse{(1-#1*Mrndgen(#1,#2))/(1-Mrndgen(#1,#2))}%
}%
\pgfmathdeclarefunction{rhorndgen}{2}{%
 \pgfmathparse{Arndgen(#1,#2)/(1-Mrndgen(#1,#2))}%
}%
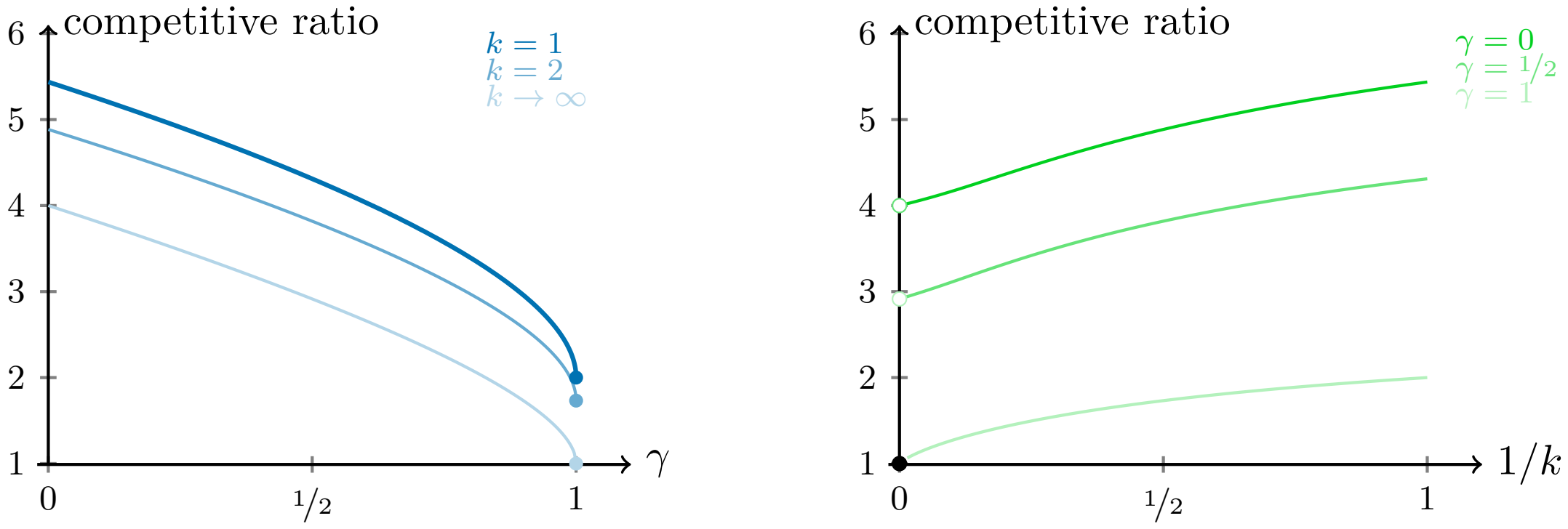
\begin{figure}[tb]
 \begin{subfigure}[b]{0.49\linewidth}
  \centering
  \begin{tikzpicture}
   \begin{axis}[
    width=5.4cm,
    height=4cm,
    scale only axis,
    xmin=-0.021,
    xmax=1.104,
    ymin=0.99,
    ymax=6.1,
    axis x line=bottom,
    axis y line=middle,
    axis line style={thick,->},
    tick style={thick},
    xtick={0,0.5,1},
    xticklabels={$0$,$\nicefrac12$,$1$},
    ytick={1,2,3,4,5,6},
    tick label style={font=\footnotesize},
    clip=false
   ]
    \addplot[color3, very thick, smooth,
      variable=\b, domain=1.0001:2.7182818285, samples=401]
      ({gamrndgen(\b,1)},{rhorndgen(\b,1)});
    \addplot[color3, only marks, mark=*, mark size=1.6pt]
      coordinates {(1,2)};

    \addplot[color3!60, thick, smooth,
      variable=\b, domain=1.0001:2.5448426621, samples=401]
      ({gamrndgen(\b,2)},{rhorndgen(\b,2)});
    \addplot[color3!60, only marks, mark=*, mark size=1.6pt]
      coordinates {(1,{sqrt(3)})};

    \addplot[color3!30, thick, smooth, domain=0:1, samples=301]
      {2-x + 2*sqrt(1-x)};
    \addplot[color3!30, only marks, mark=*, mark size=1.6pt]
      coordinates {(1,1)};

    \node[anchor=west] at (axis cs:1.104,1) {$\gamma$};
    \node[anchor=west] at (axis cs:0,6.1) {competitive ratio};

    \node[anchor=west, font=\scriptsize, color=color3]
      at (rel axis cs:0.73,0.96) {$k=1$};
    \node[anchor=west, font=\scriptsize, color=color3!60]
      at (rel axis cs:0.73,0.90) {$k=2$};
    \node[anchor=west, font=\scriptsize, color=color3!30]
      at (rel axis cs:0.73,0.84) {$k\to\infty$};
   \end{axis}
  \end{tikzpicture}
  \caption{Upper bound as a function of~$\gamma$.}
  \label{subfig:rnd-gamma-slices}
 \end{subfigure}
 \begin{subfigure}[b]{0.49\linewidth}
  \centering
  \begin{tikzpicture}
   \begin{axis}[
    width=5.4cm,
    height=4cm,
    scale only axis,
    xmin=-0.021,
    xmax=1.104,
    ymin=0.99,
    ymax=6.1,
    axis x line=bottom,
    axis y line=middle,
    axis line style={thick,->},
    tick style={thick},
    xtick={0,0.5,1},
    xticklabels={$0$,$\nicefrac12$,$1$},
    ytick={1,2,3,4,5,6},
    tick label style={font=\footnotesize},
    clip=false
   ]

    \input{competitive-ratio-plot-data-gamma-0}

    
    \input{competitive-ratio-plot-data-gamma-1-2}

    \addplot[color5!30, thick, smooth, domain=0.015:1, samples=301]
      {kfacx(x)};

    \addplot[color5!60, only marks, mark=*, mark options={fill=white}, mark size=1.8pt]
      coordinates {(0,4)};
    \addplot[color5!30, only marks, mark=*, mark options={fill=white}, mark size=1.8pt]
      coordinates {(0,{1.5 + sqrt(2)})};

    \addplot[black, only marks, mark=*, mark size=1.8pt]
      coordinates {(0,1)};

    \node[anchor=west] at (axis cs:1.104,1) {$1/k$};
    \node[anchor=west] at (axis cs:0,6.1) {competitive ratio};

    \node[anchor=west, font=\scriptsize, color=color5]
      at (rel axis cs:0.93,0.96) {$\gamma=0$};
    \node[anchor=west, font=\scriptsize, color=color5!60]
      at (rel axis cs:0.93,0.90) {$\gamma=\nicefrac12$};
    \node[anchor=west, font=\scriptsize, color=color5!30]
      at (rel axis cs:0.93,0.84) {$\gamma=1$};
   \end{axis}
  \end{tikzpicture}
  \caption{Upper bound as a function of~$1/k$.}
  \label{subfig:rnd-k-slices}
 \end{subfigure}
 \caption{Upper bound on the competitive ratio from the randomized $b$-scaling algorithm ($\gamma < 1$) and the weighted round-robin algorithm ($\gamma = 1$) for the weighted $k$-norm of completion times.}
 \label{fig:bound-randomized-panel}
\end{figure}%
\pgfmathdeclarefunction{rhodet}{1}{%
 \pgfmathparse{1-#1+1/(2*sqrt(2))*sqrt(3-#1+sqrt((9-#1)*(1-#1)))*(3+#1+sqrt((9-#1)*(1-#1)))}%
}%
\pgfmathdeclarefunction{bdet}{1}{%
 \pgfmathparse{(3-#1+sqrt((3-#1)^2-4*#1))/2}%
}%
\pgfmathdeclarefunction{gammarnd}{1}{%
 \pgfmathparse{(2*#1^2+#1-1-(2*#1^2+1)*ln(#1))/(#1+ln(#1)+1)}%
}%
\pgfmathdeclarefunction{rhornd}{1}{%
 \pgfmathparse{(#1+1)^2/(#1+ln(#1)+1)}%
}%
\begin{figure}[tb]
 \begin{subfigure}[b]{0.49\linewidth}
  \centering
  \begin{tikzpicture}
   \begin{axis}[
    width=5.4cm,
    height=4cm,
    scale only axis,
    xmin=-0.021,
    xmax=1.104,
    ymin=0.99,
    ymax=7,
    axis x line=bottom,
    axis y line=middle,
    axis line style={thick,->},
    tick style={thick},
    xtick={0,1},
    ytick={1,2,3,4,5,6},
    tick label style={font=\footnotesize},
    clip=false
   ]
    \addplot[color2, thick, smooth, domain=0:1, samples=301] {rhodet(x)};

    \addplot[color3, thick, smooth, domain=1:2.8560591473, samples=301] ({gammarnd(x)}, {rhornd(x)});

    \node[anchor=west, color2, yshift=3pt] at (0,{rhodet(0)}) {\scriptsize\cite{JSSgWW25}};
    \addplot[color2, only marks, mark=x, mark size=2.85pt, thick]
      coordinates {(0,{rhodet(0)})};
    \node[anchor=west, color3, yshift=3pt] at (0,{rhornd(2.8560591473)}) {\scriptsize\cite{JSSgWW25}};
    \addplot[color3, only marks, mark=x, mark size=2.85pt, thick]
      coordinates {((0,{rhornd(2.8560591473)})};
    \node[anchor=west, color2] at (1,2) {\scriptsize\cite{KC03}};
    \addplot[color2, only marks, mark=x, mark size=2.85pt, thick] coordinates {(1,2)};

    \addplot[dashed, gray] coordinates {(-0.021,2) (1.05,2)};

    \node[anchor=west]  at (axis cs:1.104,1) {$\gamma$};
    \node[anchor=west] at (axis cs:0,7) {competitive ratio};
   \end{axis}
  \end{tikzpicture}

  \caption{Competitive ratios.}
  \label{subfig:competitive-ratio}
 \end{subfigure}
 \begin{subfigure}[b]{0.49\linewidth}
  \centering
  \begin{tikzpicture}
   \begin{axis}[
    width=5.4cm,
    height=4cm,
    scale only axis,
    xmin=-0.021,
    xmax=1.104,
    ymin=0.99,
    ymax=9.143,
    axis x line=bottom,
    axis y line=middle,
    axis line style={thick,->},
    tick style={thick},
    xtick={0,1},
    ytick={1,2,3,4,5,6,7,8},
    tick label style={font=\footnotesize},
    clip=false
   ]
    \addplot[color2, thick, smooth, domain=0:1, samples=301] {bdet(x)};

    \addplot[color3, thick, smooth, domain=1:2.8560591473, samples=301] ({gammarnd(x)},{x^2});

    \addplot[dashed,gray] coordinates {(-0.021,1) (1.05,1)};

    \node[anchor=west] at (axis cs:1.104,0) {$\gamma$};
    \node[anchor=west] at (axis cs:0,9.143) {$b$};
   \end{axis}
  \end{tikzpicture}

  \caption{Optimal scaling factors.}
  \label{subfig:scaling-factor}
 \end{subfigure}
 \caption{Tight competitive ratios and optimal scaling factors~$b$ of the deterministic (\colortwoname) and randomized (\colorthreename) $b$-scaling strategies for minimizing total weighted completion time as a function of the recall factor~$\gamma$. 
 The ratios at $\gamma = 0$ are due to Jäger et al.~\cite{JSSgWW25}.
 The ratio~$2$ of weighted round-robin at $\gamma = 1$ is due to Kim and Chwa~\cite{KC03}.}
 \label{fig:competitive-ratio}
\end{figure}
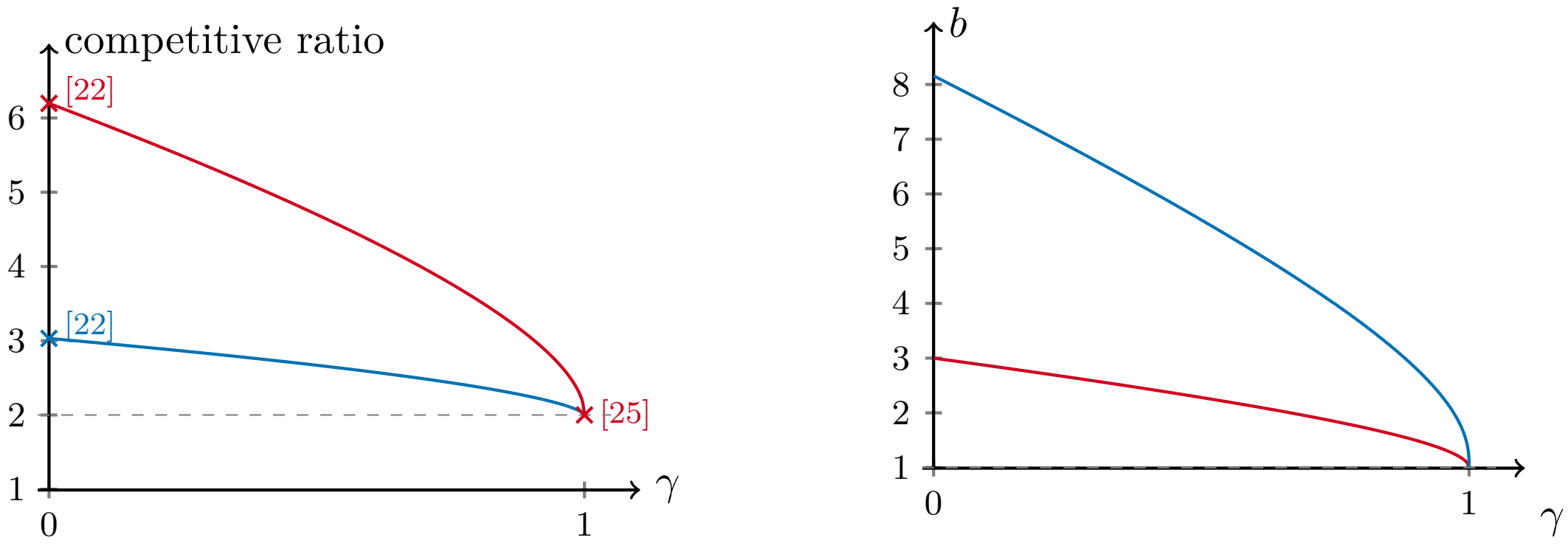%

\paragraph{General upper bounds.}
For $\gamma<1$, we analyze the $b$-scaling algorithm, which processes jobs in proportion to their weights over rounds of exponentially increasing length.
For every $k\in\mathbb N$, its competitive ratio for the weighted $k$-norm of completion times is at most
$\smash{\frac{b(b-\gamma)}{b-1}(k+1)^{\nicefrac{1}{k}}}$.
The optimum of this ratio is independent of~$k$, so that we obtain one algorithm for all norms.
Choosing $b=1+\sqrt{1-\gamma}$ minimizes this bound and yields
$(2-\gamma+2\sqrt{1-\gamma})(k+1)^{\nicefrac{1}{k}}$; see \cref{fig:bounds-panels}.
As in the analysis in \cite{JSSgWW25}, we round processing times to geometric thresholds and compare the resulting completion times with those of weighted round-robin on an inflated instance, losing the factor $\frac{b(b-\gamma)}{b-1}$.
We prove that weighted round-robin attains ratio $(k+1)^{\nicefrac{1}{k}}$ for lossless preemption, extending the unweighted result of Moseley and Vardi~\cite{MOSELEY202220} and matching our lower bound. While Moseley and Vardi proved the bound by induction on $k$, our proof is based on the continuous relaxation, whose optimum completes the jobs in the order of their Smith ratios. 
The $k$th power of the weighted $k$-norm of the WRR schedule can be decomposed into $k+1$ symmetric parts, and each of them can be bounded by the $k$th power of the optimal objective value.

As $\gamma\to1$, the optimal scaling factor converges to~$1$, the algorithm approaches weighted round-robin, and the bound converges to $(k+1)^{\nicefrac{1}{k}}$, establishing the $b$-scaling strategy as a natural extension of weighted round-robin to lossy preemption.
These deterministic results are proved in \cref{sec:k-norm}; see \cref{thm:det-k-norm,thm:round-robin}.

Introducing a random offset of the processing intervals and a random job order improves the upper bound to
$\smash{\frac{b-\gamma}{b-1}\bigl(\frac{k+1}{k}\frac{b^k-1}{\ln b}\bigr)^{\nicefrac{1}{k}}}$.
As in \cite{JSSgWW25}, averaging the geometric-rounding loss over the random offset sharpens the comparison with the inflated instance.
This result is proved in \cref{sec:k-norm}; see \cref{thm:rand-k-norm}.
The bound for the optimal choice of~$b$ is illustrated in \cref{fig:bound-randomized-panel}.

\paragraph{Tight bounds for total weighted completion time.}
The preceding analysis is tight for $\gamma=1$, but not for the $b$-scaling algorithms when $\gamma<1$.
For total weighted completion time ($k=1$), we determine the exact competitive ratios of both variants.
The deterministic algorithm has competitive ratio
\[
\smash{1+\frac{2b^{3/2}}{b-1}+\gamma\frac{1-2\sqrt b-b}{b-1}},
\qquad \text{minimized at} \qquad
\smash{b=\frac{3-\gamma+\sqrt{(3-\gamma)^2-4\gamma}}{2}}.
\]
The randomized algorithm has exact competitive ratio
$\smash{\frac{\sqrt b(1-\gamma)+2b-1-\gamma}{\sqrt b\ln b}}$.
Following the techniques from \cite{JSSgWW25}, both analyses express the objective through weighted mutual delays and reduce the worst-case ratio to a spectral bound; the randomized analysis works with expected delays and increasingly fine geometric buckets. 
Unlike in the original analyses, the overestimates of the mutual delays depend on $\gamma$, changing constants in subsequent computations.
Matching instances are obtained by approximating the corresponding extremal eigenvectors.
The deterministic analysis and tightness construction appear in \cref{sec:deterministic}; see \cref{thm:deterministic:b-scaling,thm:deterministic:tightness}.
The randomized analysis and tightness proof are given in \cref{sec:random}; see \cref{thm:comp_ratio_rand,thm:tightness-rand}.
These results generalize the tight ratios of Jäger et al.~\cite{JSSgWW25} for kill-and-restart scheduling ($\gamma=0$).
The ratios and their optimal scaling factors are shown in \cref{fig:competitive-ratio}.

\paragraph{Identical parallel machines.}
Finally, we consider total weighted completion time on identical parallel machines without migration.
Our randomized algorithm assigns each job independently and uniformly to a machine and then runs randomized $b$-scaling on each machine.
We prove in \cref{sec:random-assignment} that its competitive ratio is at most
$\smash{\frac32\frac{\sqrt b(1-\gamma)+2b-1-\gamma}{\sqrt b\ln b}}$; see \cref{thm:random-assignment}.
The proof conditions on the random assignment, applies the single-machine guarantee on each machine, and then uses the $3/2$ bound for random assignment followed by WSPT.
To the best of our knowledge, in the kill-and-restart case ($\gamma=0$), this is the first competitive algorithm for weighted completion time and the first competitive non-migratory algorithm on identical machines.
With the optimal choice of~$b$, its competitive ratio is approximately~$4.547$, improving on the previously known ratio of~$9.899$ for a deterministic migratory algorithm for unweighted jobs~\cite{JSSgWW25}.

\subsection{Related Work}


Most work on non-clairvoyant scheduling has not considered preemption costs. 
Following the seminal work of Motwani, Phillips, and Torng~\cite{MPT94} showing that round-robin has a competitive ratio of $2$ for total completion time on a single machine, this result has been generalized to various extensions, including weighted completion time on identical parallel machines~\cite{BBEM12}, unweighted completion time on related machines or with restricted assignment~\cite{JLM25}, weighted completion time with precedence constraints~\cite{JW24} or with release dates~\cite{JSSgWW25}. 
For more general settings, such as weighted jobs on unrelated machines, larger constants are known, ranging up to the most general polytope scheduling problem, for which a $27$-competitive preemptive algorithm is known~\cite{JLM25}. 
When jobs are released over time, an alternative objective function that is often studied is the total (weighted) flow time, where the flow time of a job is the difference between its completion time and its release date~$r_j$~\cite{BL04,CGKK04,IKM17,IKMP14,MPT94,KC03}.

The (weighted) $k$-norm of flow times was introduced by Bansal and Pruhs~\cite{BP04,BP10} as a compromise between optimizing the average and the maximum flow time. Chekuri, Goel, Khanna, and Kumar~\cite{CGKK04} studied this objective for identical parallel machines. They analyzed an algorithm that assigns jobs uniformly at random to machines and applies the well-known preemptive non-clairvoyant SETF rule for each machine. Fox, Im, Kulkarni, and Moseley~\cite{FIKM19} generalized the $k$-norm of flow time to objective functions of the form $\sum_{j=1}^n w_j f(C_j - r_j)$ for an arbitrary convex function~$f$. Bansal and Pruhs~\cite{BP04} gave a generic transformation yielding an $O(1)$-competitive non-clairvoyant algorithm for the weighted $k$-norm of completion times. For the unweighted case without release dates, Moseley and Vardi~\cite{MOSELEY202220} proved that round-robin is a $(k+1)^{\nicefrac{1}{k}}$-competitive preemptive algorithm.

Jäger et al.~\cite{JSSgWW25} were the first to consider competitive non-clairvoyant kill-and-restart strategies for the total weighted completion-time objective. They established tight competitive ratios for the weighted completion time obtained by the deterministic and randomized $b$-scaling algorithm, as well as upper bounds for jobs released over time and unweighted jobs on identical parallel machines. Feng, Yang, and Zhang~\cite{FYZ26} adapted the geometric scaling idea to a memory-constrained multi-processor scheduling model arising in LLM inference.


In clairvoyant scheduling, where the processing times are known in advance, there is no benefit to preemption when all jobs are released at time~$0$. The Shortest Processing Time rule minimizes the unweighted $k$-norm of completion times on a single machine. The exact computational complexity of minimizing the weighted $k$-norm for $k \neq 1$ on a single machine is open; see, e.g., \cite{BDNV17}. However, there is a PTAS for the more general objective function $\sum_{j=1}^n w_j f(C_j)$ for an arbitrary non-decreasing function~$f$~\cite{MV18}. Minimizing the unweighted $2$-norm on identical machines is NP-hard~\cite{CL04}, and there are preemptive approximation algorithms that either have a non-constant performance guarantee~\cite{Mos19} or run in quasi-polynomial time~\cite{ARW24}.

Even in clairvoyant scheduling, preemption may help with jobs released over time. Different approaches to account for preemption overhead have been proposed in this context. One approach is to add a constant penalty for each preemption to the objective function~\cite{BLSS06}. In contrast, we assume that when resuming a job, some re-familiarization time is needed, during which no progress is made. While we model this time as a fraction of the current progress of the job, previous work assumes either progress-independent setup times~\cite{LC04,CLL12,KHRW12} or the kill-and-restart model~\cite{Ves97,vSLP05,GSYZ25}, in which it equals the previous progress.

\section{Preliminaries} \label{sec:preliminaries}

We denote by $\norm{\cdot}_{k, \vec{w}}$ the weighted $k$-norm, i.e., for every vector $\vec{x} \in \R^n$, we have $\norm{\vec{x}}_{k, \vec{w}} \coloneqq \smash{\bigl(\sum_{i = 1}^n w_i \abs{x_i}^k\bigr)^{\nicefrac{1}{k}}}$.
For the weighted $1$-norm, we drop the subindex and write $\norm{\vec{x}}_{\vec{w}} \coloneqq \norm{\vec{x}}_{1, \vec{w}}$.

We investigate bounds on the achievable competitive ratio in the lossy preemption model for any fixed recall factor~$\gamma$ and the weighted $k$-norm of completion times for $k \in \N$. 
Formally, we consider $n$ jobs~$j \in [n] \coloneqq \{1, \dotsc, n\}$, all available at time $0$, with weights~$\vec{w} = (w_j)_j \in \R_{>0}^n$ and unknown processing volumes~$\vec{p} = (p_j)_j \in \R_{>0}^n$. 
The processing volume corresponds to the time required to complete the job if it is processed continuously. A tuple $(\vec p, \vec w)$ of processing volumes and weights is called an instance. The goal is to find a schedule with completion times $\vec{C} = (C_j)_j \in \R^n_{>0}$ minimizing~$\norm{\vec{C}}_{k, \vec{w}}$.

We investigate \emph{non-clairvoyant} algorithms, i.e., algorithms that are not allowed to use the information on the exact processing volume~$p_j$ of a job~$j$ before it is completed. Since non-clairvoyant, non-preemptive algorithms cannot be constant competitive, we allow preemption within the following model depending on a fixed \emph{recall factor} $\gamma \in [0,1]$. Every job~$j$ starts with progress $Y_j = 0$ that is continuously increased when it is processed without preemption. If a job is interrupted before it is completed (i.e., before its progress $Y_j$ reaches its processing volume~$p_j$), on its next start a period of re-familiarization is needed. When the next processing interval of the job has a duration of $\tau$, then its first $\min\{\tau, (1-\gamma) Y_j\}$ time units are spent getting back into the job. Only after that will new progress be made, so that the progress at the end of the interval will be $Y'_j = \max\{Y_j, \gamma Y_j + \tau\}$. If the length of every processing interval is at least the time needed for re-familiarization (i.e., $\tau \geq (1-\gamma) Y_j$), then this model is equivalent to losing a factor of $(1-\gamma)$ of the current progress on every interruption. In this case, we say that $\gamma Y_j$ progress is retained after interruption.

An optimal schedule does not use preemption. The completion times of the jobs in an optimal schedule for the instance~$(\vec p, \vec w)$ are denoted by $\vec{C}^{\opt}(\vec p, \vec w) = (C^{\opt}_j(\vec p, \vec w))_j$.
For the case of $k=1$, the optimum is achieved by processing all jobs in increasing order of their \emph{Smith ratios} $s_j \coloneqq p_j / w_j$. 
We evaluate the performance of an algorithm by its competitive ratio. For a deterministic algorithm~$\alg$, the competitive ratio is
\[
 \sup_{n \in \N,\, \vec p, \vec w \in \R^n_{>0}}
 \frac{\wknorm{\vec w}{k}{\vec C^{\alg}(\vec p, \vec w)}}
      {\wknorm{\vec w}{k}{\vec C^{\opt}(\vec p, \vec w)}}.
\]
Here, $\vec C^{\alg}(\vec p, \vec w) \in \R^n_{>0}$ denotes the vector of completion times resulting from the algorithm on $(\vec p, \vec w)$. We also investigate the competitive ratios of randomized algorithms against an oblivious adversary who knows the randomized algorithms, but not the realizations of its random draws. The competitive ratio is then defined as
\[
 \sup_{n \in \N,\, \vec p, \vec w \in \R^n_{>0}}
 \frac{\mathbb{E}\bigl[\wknorm{\vec w}{k}{\vec C^{\alg}(\vec p, \vec w)}\bigr]}
      {\wknorm{\vec w}{k}{\vec C^{\opt}(\vec p, \vec w)}}.
\]

\paragraph*{The $b$-Scaling Algorithm}

We now give a detailed description of the weighted $b$-scaling algorithm for a fixed scaling factor~$b > 1$. We use a general formulation, which encompasses both the deterministic and the randomized algorithm to be studied. This depends on a parameter~$\xi \in [0,1]$ and a job order~$\sigma \in \mathcal S_n$.
The algorithm proceeds in rounds indexed by $i \in \Z$. In round~$i$, each remaining job is processed until completion or until its accumulated progress reaches $w_j b^{i+\xi}$ according to the order~$\sigma$. Then, in the next round, a re-familiarization period of $(1 - \gamma) w_j b^{i+\xi}$ time units is needed or, equivalently, $\gamma w_j b^{i+\xi}$ progress is retained after the interruption. Therefore, it takes $w_j (b^{i+1+\xi} - \gamma b^{i+\xi})$ time until the target progress for the next round is reached. Hence, in every round~$i$, every unfinished job~$j$ is processed for $\min \{ w_j b^{i + \xi}, p_j\} - \gamma w_j b^{i-1+\xi}$ time units. In particular, job~$j$ is completed in the round with index
    $q_j \coloneqq \lceil \log_b s_j  - \xi \rceil$,
where $s_j = p_j / w_j$ is the Smith ratio of the job.
Since the rounds are indexed by $\Z$, the algorithm starts with arbitrarily short rounds. This can be seen as the limit of the algorithm starting at round~$q_0$ for $q_0 \to -\infty$. More details about the formal model can be found in \cite{JSSgWW25}.

The deterministic algorithm considers a fixed offset $\xi = 0$ and job order $\sigma = \operatorname{id}$, while the randomized variant uses a random order and a uniformly distributed offset from $[0,1]$.

\section{Lower Bound for Deterministic Strategies}
\label{sec:lowerbound}

\begin{theorem}\label{thm:lower_bound}
 Every deterministic non-clairvoyant algorithm with a recall factor of $\gamma \in [0,1]$ has a competitive ratio of at least $\smash{\bigl(\frac{(2-\gamma)^{k+1}-1}{1-\gamma}\bigr)^{\nicefrac 1 k}}$ for $\gamma < 1$ and $(k+1)^{\nicefrac 1 k}$ for $\gamma=1$ for minimizing the $k$-norm of completion times.
\end{theorem}

The lower bound is illustrated by the dashed curves in \cref{fig:bounds-panels}. It applies even to the unweighted $k$-norm. The known lower bounds for non-clairvoyant algorithms that can remember all progress ($\gamma = 1$)~\cite{MPT94} and of algorithms that cannot retain any progress ($\gamma = 0)$~\cite{JSSgWW25} arise as special cases. For $k = 1$, the bound simplifies to $3-\gamma$, and for $k \to \infty$, it converges from above to $2-\gamma$. In particular, the competitive ratio is at least $2-\gamma$ for every finite $k$, while a trivial $1$-competitive algorithm exists for $k = \infty$. This ``discontinuity at $\infty$'' can be seen in \cref{subfig:k-slices}.

In the proof below, for each fixed $k$, $\gamma$, and deterministic algorithm, we construct a sequence of instances on which the algorithm cannot perform better. This starts with a large number of indistinguishable jobs that do not complete before time~$1$. If the algorithm never interrupts a job after time~$1$, then the processed job will be long, while all others are almost finished at that time. Otherwise, let $t$ be the next interruption time after time~$1$ and let $B_j$ denote the total time spent on job~$j$ by time~$t$. We set its processing time to $B_j+\delta$ for a small $\delta>0$. Since its progress is at most $B_j$, it needs at least $(1-\gamma)B_j+\delta$ more time. When the number of jobs goes to $\infty$, the $k$-norm of the completion time vectors can be approximated by the $\mathcal L^k$-norm of continuous functions. For this continuous limit, the best case for the algorithm occurs when it processes all jobs equally, which realizes the claimed lower bound.

\begin{proof}
 Let \[\alpha \coloneqq (k+1) \int_0^1 (1+(1-\gamma)\xi)^k\,\mathrm d \xi = \begin{cases*} \frac{(2-\gamma)^{k+1}-1}{1-\gamma} &\text{for } $\gamma < 1$,\\ k+1 &\text{for }$\gamma = 1$. \end{cases*}\]
 We proceed to prove that any deterministic non-clairvoyant algorithm has a competitive ratio of at least $\alpha^{\nicefrac 1 k}$. We consider a fixed deterministic algorithm, and we construct an instance for which the algorithm has competitive ratio of at least $\alpha^{\nicefrac 1 k} - \varepsilon$ for an arbitrarily small $\varepsilon > 0$ using the following adversarial strategy. We restrict ourselves to non-idling algorithms because idle time cannot improve the competitive ratio.
 
 There are $n = n_\varepsilon$ unit-weight jobs, where $n_\varepsilon \ge 2^{k+1}-1$ will be determined later. The processing times of the jobs are larger than the progress made by the algorithm before time~$1$. Let $j^*$ be the job that is executed at time~$1$.
 
 If the algorithm never interrupts this job after time~$1$, then we set $p_{j^*} \coloneqq M > 1$ and $p_{j'} \coloneqq 2$ for all other jobs. Then $\alg^k \geq n \cdot M^k$, while $\opt^k \leq \sum_{j=1}^{n-1} (2j)^k + (2(n-1) + M)^k$. When $M \to \infty$, the ratio $\smash{\alg^k / \opt^k}$ thus converges to $n \ge 2^{k+1} - 1 = (k+1) \int_0^1 (1+t)^k\,\mathrm d t \ge \alpha$.

 If the algorithm interrupts $j^*$ at some time $t \ge 1$, then we set the processing time of all jobs~$j$ to $p_j \coloneqq B_j + \delta$, where $B_j$ is the total time spent on the job before time~$t$ and $\delta > 0$ is small enough. Then, after time~$t$ every job~$j$ retains $\gamma Y_j \le \gamma B_j$ progress, so its remaining processing time is at least $B_j + \delta - \gamma Y_j \ge (1-\gamma) (B_j + \delta)$. 
 Assume that $p_1 \le \cdots \le p_n$. Then $C_j^{\opt}(\vec p, \vec 1) = C_j^{\spt} (\vec p, \vec 1) = \sum_{i=1}^j p_i$ for all $j \in [n]$. Therefore, $\opt^k = \sum_{j=1}^n (C_j^\spt (\vec p, \vec 1))^k$. On the other hand, the algorithm needs to finish at least $(1-\gamma) p_j$ of each job after time~$t$. Since the instance is unit-weight and, hence, every job's completion time contributes equally, we obtain a lower bound on the objective of the algorithm assuming that it processes only $(1-\gamma)p_j$ of each job~$j$ and does that in the optimal SPT-order. Then it completes job~$j$ at time~$C_j^{\alg} (\vec p, \vec 1) \ge t + (1-\gamma) C_j^{\spt} (\vec p, \vec 1)$. With $B \coloneqq \sum_{j=1}^n B_j \leq t$, we obtain $\smash{C_j^{\alg} (\vec p, \vec 1) \ge B + (1-\gamma) C_j^{\spt} (\vec p, \vec 1)}$ and, thus, $\smash{\alg^k \ge \sum_{j=1}^n \bigl(B+(1-\gamma) C_j^\spt (\vec p, \vec 1)\bigr)^k}$. 
 We set \begin{align*} \bar p^{(n)}_j &\coloneqq \frac{p_j}{B + n \delta}, &&\text{ and } &\bar C^{(n)}_j &\coloneqq \frac{C_j^{\spt}}{B + n \delta} = \sum_{i=1}^j \bar{p}^{(n)}_i\end{align*} and obtain
 \[
 \frac{\alg^k}{\opt^k} \ge \frac{\sum_{j=1}^n \bigl(B+(1-\gamma)C_j^\spt (\vec p, \vec 1)\bigr)^k}{\sum_{j=1}^n (C_j^\spt (\vec p, \vec 1))^k} 
 \geq \frac{\sum_{j=1}^n \bigl(1+(1-\gamma)\bar C^{(n)}_j \bigr)^k}{\sum_{j=1}^n (\bar C^{(n)}_j)^k} - \frac\varepsilon2,\]
 where we used the fact that $\frac{B}{B + n\delta} < 1$ is arbitrarily close to $1$ if $\delta$ is chosen small enough.
 Note that $\smash{\bar C^{(n)}_n = \sum_{j=1}^n \bar p^{(n)}_j = 1}$ and $\smash{\bar p^{(n)}_j \le \bar p^{(n)}_{j+1}}$ for $j=1,\dotsc,n-1$. 

 We define the function
 \[
    q^{(n)} \colon [0,1] \to \R, \quad x \mapsto \bar{C}_{i-1}^{(n)} + n \bar p^{(n)}_i \bigl( x - \tfrac{i-1}{n} \bigr) \quad \text{for} \quad x \in \bigl[\tfrac{(i-1)}{n}, \tfrac{i}{n} \bigr]
 \]
 that linearly interpolates between the points $\bigl( \tfrac{i}{n}, \bar{C}^{(n)}_i \bigr)$, $i=0, \dotsc, n$, where $\bar C_0^{(n)} \coloneqq 0$. Note that $\smash{\bar{p}^{(n)}_j > 0}$ (since $\delta > 0$) and therefore, the function $\smash{q^{(n)}}$ is strictly increasing. Additionally, we have $\smash{q^{(n)} \bigl(\frac{i}{n}\bigr) = \bar{C}^{(n)}_i}$, and, thus,
 \[
    \frac{\sum_{j=1}^n \bigl(1+(1-\gamma)\bar C^{(n)}_j \bigr)^k}{\sum_{j=1}^n (\bar C^{(n)}_j)^k}
    =
    \frac{\frac{1}{n} \sum_{j=1}^n \bigl(1+(1-\gamma) q^{(n)}(\frac{j}{n}) \bigr)^k}{\frac{1}{n} \sum_{j=1}^n \bigl(q^{(n)}(\frac{j}{n})\bigr)^k}
    \eqqcolon \frac{N_n}{D_n}
    .
 \]
 If $\liminf_{n \to \infty} D_n = 0$, then there is a subsequence $n_r$ such that
 \[
   \lim_{r \to \infty}\frac{N_{n_r}}{D_{n_r}}
   \geq \lim_{r \to \infty}\frac{1}{D_{n_r}}
   = \infty.
 \]
 Along this subsequence the ratio becomes arbitrarily large, so the lower bound is valid. Therefore, we assume now that $\liminf_{n \to \infty} D_n > M$ for some $M > 0$.
 
 Since the functions $x \mapsto h^{(n)}_1(x) \coloneqq \bigl(1+(1-\gamma) q^{(n)}(x) \bigr)^k$ and $x \mapsto h^{(n)}_2(x) \coloneqq (q^{(n)}(x))^k$ are uniformly bounded and non-decreasing, we have 
 \[
     0 \leq \frac{1}{n} \sum_{j=1}^n h^{(n)}_{\ell}\Bigl(\frac{j}{n}\Bigr) - \int_0^1 h^{(n)}_{\ell}(x) \, \mathrm{d}x \leq  \frac{h^{(n)}_{\ell}(1) - h^{(n)}_{\ell}(0)}{n}
    \quad \text{for } \ell =1,2.
 \]
 Hence, for $n$ large enough, we get
 \[
    \frac{N_n}{D_n} \geq \frac{\int_0^1 h^{(n)}_1(x) \,\mathrm{d}x}{\int_0^1 h^{(n)}_2(x) \,\mathrm{d}x} - \frac{\varepsilon}{2}
    =
    \frac{\int_0^1 \bigl(1+(1-\gamma) q^{(n)}(x) \bigr)^k \,\mathrm{d}x}{\int_0^1 \bigl(q^{(n)}(x)\bigr)^k \,\mathrm{d}x} - \frac{\varepsilon}{2}
 \]
 as well as $\int_0^1 h^{(n)}_2(x) \,\mathrm{d}x \geq M/2 > 0$ since $\liminf_{n \to \infty} D_n = \liminf_{n \to \infty} \frac{1}{n}\sum_{j=1}^n h^{(n)}_2(\frac{j}{n}) > M$.

 The function $q^{(n)}$ is strictly increasing, convex and differentiable for almost all $x \in [0,1]$, so its inverse function~$(q^{(n)})^{-1}$ is concave and its derivative $w(x) \coloneqq \bigl( (q^{(n)})^{-1} \bigr)' (x)$ exists almost everywhere and is non-negative and non-increasing. Substituting $\xi \coloneqq q^{(n)}(x)$, we obtain
 \begin{align*}
    \frac{\int_0^1 \bigl(1+(1-\gamma) q^{(n)}(x) \bigr)^k \,\mathrm{d}x}{\int_0^1 \bigl(q^{(n)}(x)\bigr)^k \,\mathrm{d}x} 
    &=
    \frac{\int_0^1 \bigl(1+(1-\gamma) \xi \bigr)^k w(\xi) \,\mathrm{d}\xi}{\int_0^1 \xi^k w(\xi) \,\mathrm{d}\xi}
    \\
    &=
    \frac{\int_0^1 \bigl(\frac{1}{\xi}+(1-\gamma) \bigr)^k \xi^k w(\xi) \,\mathrm{d}\xi}{\int_0^1 \xi^k w(\xi) \,\mathrm{d}\xi}
    =
    \frac{\int_0^1 \rho(\xi) \xi^k w(\xi) \,\mathrm{d}\xi}{\int_0^1 \xi^k w(\xi) \,\mathrm{d}\xi},
 \end{align*}
 where $\rho(\xi) \coloneqq \bigl(\frac{1}{\xi}+(1-\gamma) \bigr)^k$ is also a non-increasing function on $(0,1]$.
 Using the weighted Chebyshev integral inequality (see, e.g., Mitrinovi{\'c}~\cite[Theorem~10 in Section~2.5]{Mit70}), we obtain 
 \begin{align*}
    \frac{\int_0^1 \rho(\xi) \xi^k w(\xi) \,\mathrm{d}\xi}{\int_0^1 \xi^k w(\xi) \,\mathrm{d}\xi}
    &\geq 
    \frac{\int_0^1 \rho(\xi) \xi^k \,\mathrm{d}\xi}{\int_0^1 \xi^k \,\mathrm{d}\xi}
    =
    \frac{\int_0^1 \bigl(1+(1-\gamma) \xi \bigr)^k \,\mathrm{d}\xi}{\int_0^1 \xi^k \,\mathrm{d}\xi} = \alpha.
\end{align*}
 Thus, for every $\varepsilon > 0$, we can choose $n = n_{\varepsilon}$ large enough such that $\alg^k/\opt^k \geq \alpha - \epsilon$. Applying the $k$th root yields the claim.
\end{proof}

\section{Analysis for Weighted \texorpdfstring{$k$}{k}-Norm of Completion Times}\label{sec:k-norm}

Our main results in this section are upper bounds on the competitive ratios of the deterministic and randomized $b$-scaling algorithms for the weighted $k$-norm of completion times as a function of the recall factor~$\gamma$. In \cref{sec:deterministic,sec:random}, we give improved tight bounds for $k=1$.
Our first result deals with the deterministic $b$-scaling algorithm.

\begin{theorem} \label{thm:det-k-norm}
 Let $k \in \mathbb N$ and $\gamma \in [0,1]$.
 The deterministic $b$-scaling algorithm is \linebreak$\smash{(\frac{b(b-\gamma)}{b-1}(k+1)^{\nicefrac{1}{k}})}$-competitive for minimizing the weighted $k$-norm of job completion times. If $\gamma < 1$, this is minimized for $\smash{b = 1+\sqrt{1-\gamma}}$, yielding a bound of $\smash{\bigl(2-\gamma + 2 \sqrt{1-\gamma}\bigr)(k+1)^{\nicefrac{1}{k}}}$.
\end{theorem}

For $\gamma \to 1$, the algorithm converges to weighted round-robin and the corresponding competitive ratio converges to~$(k+1)^{\nicefrac{1}{k}}$. The weighted round-robin algorithm processes all remaining jobs~$j$ continuously with rates~$y_j^{\wrr}(t)$ proportional to their weights, which is equivalent to cyclically processing the remaining jobs for intervals of length~$w_j \varepsilon$ for $\varepsilon \to 0$. We show below, that this is indeed the competitive ratio of weighted round-robin algorithm with lossless preemption.

\begin{theorem}\label{thm:round-robin}
Let $k \in \mathbb{N}$ and $\gamma = 1$. The weighted round-robin algorithm is $(k+1)^{\nicefrac{1}{k}}$-competitive for minimizing the weighted $k$-norm of job completion times.
\end{theorem}

As shown in \cref{fig:bounds-panels}, the bound matches the lower bound from \cref{thm:lower_bound} for any deterministic preemptive algorithm.
Moseley and Vardi~\cite{MOSELEY202220} proved this bound for unweighted jobs by induction on $k$.

\begin{proof}
 We use a continuous time-indexed relaxation closely related to that of Anand, Garg, and Kumar~\cite{AGK12}, in which jobs are viewed as divisible into infinitesimal pieces of sand.
 The $k$th power of its objective function is $\sum_{j=1}^n \frac{w_j}{p_j} \int_0^\infty y_j(t) \cdot t^k \,\mathrm d t$, where $y_j(t)$ is the processing rate of (sand corresponding to) $j$ at time~$t$. This is indeed a relaxation because if $y$ corresponds to a schedule, then $\frac{w_j}{p_j} \int_0^\infty y_j(t) \cdot t^k \,\mathrm d t \le \frac{w_j}{p_j} C_j^k \int_0^\infty y_j(t)\,\mathrm d t = w_j C_j^k$ for every job~$j$.
 The advantage of this relaxation is that an optimal solution is obtained by the $\wspt$ rule, which orders the jobs by $s_j$~\cite{ALNK19}, i.e., it is given by $y_j^{\wspt}(t) = 1$ if $t \in [S_j^{\wspt}, C_j^{\wspt})$ and $y_j^{\wspt}(t) = 0$ otherwise. The $k$th power of the optimal value of the relaxation is thus
 \[
  L \coloneqq \sum_{j=1}^n \frac{w_j}{p_j} \int_0^\infty y^{\wspt}_j(t) \cdot t^k \,\mathrm d t.
 \]
 For any two jobs $j, j'$ with $s_j \le s_{j'}$, during $[0,\min\{C_j^{\wrr}, C_{j'}^{\wrr}\}\bigr)$ it holds that $y_{j'}^{\wrr}(t)/w_{j'} = y_j^{\wrr}(t)/w_j$. Therefore, $C_j^{\wrr} \le C_{j'}^{\wrr}$. Hence, $j$ delays $j'$ by $p_j = w_j s_j$, and $j'$ delays $j$ by $\int_0^{C_j^{\wrr}} y_{j'}^{\wrr}(t)\,\mathrm d t = w_{j'} \cdot \int_0^{C_j^{\wrr}} y_j^{\wrr}(t)\,\mathrm d t / w_j = w_{j'} s_j$. Since this holds for every pair of jobs, we have 
 \begin{equation}
  C_j^{\wrr} = \sum_{j'=1}^n w_{j'} \min \{s_j, s_{j'}\} = \sum_{j'=1}^n \frac{p_{j'}}{s_{j'}} \min\{s_j, s_{j'}\}.\label{eq:wrr-completion-time}
 \end{equation}
 Therefore,
 \[\wknorm{\vec w}{k}{\vec C^{\wrr}(\vec p, \vec w) }^k = \sum_{j=1}^n w_j (C_j^{\wrr})^k = \sum_{j=1}^n \frac{p_j}{s_j} \biggl(\sum_{j'=1}^n \min\{s_j, s_{j'}\} \frac{p_{j'}}{s_{j'}} \biggr)^k.\]
 Expanding the power yields
 \begin{align*}
  \wknorm{\vec w}{k}{\vec C^{\wrr}(\vec p, \vec w) }^k &= \sum_{j=1}^n \frac{p_j}{s_j} \sum_{j_1=1}^n \cdots \sum_{j_k=1}^n \prod_{i=1}^k \Bigl(\min\{s_j, s_{j_i}\} \frac{p_{j_i}}{s_{j_i}}\Bigr) \\
  &= \sum_{j_0=1}^n \sum_{j_1=1}^n \cdots \sum_{j_k=1}^n \biggl(\prod_{i=0}^k p_{j_i} \biggr)\biggl(\prod_{i=0}^k \frac{1}{s_{j_i}} \biggr) \biggl(\prod_{i=1}^k \min\{s_{j_0},s_{j_i}\} \biggr).\end{align*}

 All jobs run continuously for $p_j$ time units in the WSPT schedule. Therefore, we have $p_j = \int_{S_j^{\wspt}}^{C_j^{\wspt}} 1 \,\mathrm{d} t = \int_{0}^{\infty} y_j^{\wspt}(t) \,\mathrm{d} t$ and obtain
  \begin{multline*}
  \sum_{j_0=1}^n \sum_{j_1=1}^n \cdots \sum_{j_k=1}^n \int_{0}^{\infty} \int_{0}^{\infty} \cdots \int_{0}^{\infty} \biggl(\prod_{i=0}^k \frac{y_{j_i}^{\wspt}(t_i)}{s_{j_i}}\biggr) \biggl( \prod_{i=1}^k \min\{s_{j_0},s_{j_i}\}\biggr)\,\mathrm d t_k\cdots \mathrm dt_1\,\mathrm d t_0 \\
  = \int_0^\infty \int_0^\infty \cdots \int_0^\infty \sum_{j_0=1}^n \sum_{j_1=1}^n \cdots \sum_{j_k=1}^n \biggl(\prod_{i=0}^k \frac{y_{j_i}^{\wspt}(t_i)}{s_{j_i}} \biggr)\biggl( \prod_{i=1}^k \min\{s_{j_0},s_{j_i}\}\biggr)\,\mathrm d t_k\cdots \mathrm dt_1\,\mathrm d t_0.
 \end{multline*}
 For $h \in \{0,1,\dotsc,k\}$ let $T_h = \bigl\{(t_0,\dotsc,t_k) \in \R_{\ge 0}^{\{0,\dotsc,k\}} \bigm| t_h = \max \{t_i \mid i \in \{0,\dotsc,k\}\bigr\}$. Then $\R_{\ge 0}^{\{0,\dotsc,k\}} = \bigcup_{h=0}^k T_h$, and the pairwise intersections are null sets. Therefore, the above is equal to
 \begin{multline*}
  \sum_{h=0}^k \int_{T_h} \sum_{j_0=1}^n \sum_{j_1=1}^n \cdots \sum_{j_k=1}^n \biggl(\prod_{i=0}^k \frac{y_{j_i}^{\wspt}(t_i)}{s_{j_i}} \biggr)\biggl( \prod_{i=1}^k \min\{s_{j_0},s_{j_i}\} \biggr)\,\mathrm d (t_0,\dotsc,t_k) \\
  \le \sum_{h=0}^k \int_{T_h} \sum_{j_0=1}^n \sum_{j_1=1}^n \cdots \sum_{j_k=1}^n \biggl(\prod_{i=0}^k \frac{y_{j_i}^{\wspt}(t_i)}{s_{j_i}} \biggr)\biggl( \prod_{\substack{i=0\\i \neq h}}^k s_{j_i} \biggr)\,\mathrm d (t_0,\dotsc,t_k),
\end{multline*}
where we used that for $i \in \{1,\dotsc,k\} \setminus \{h\}$ it holds that $\min\{s_{j_0}, s_{j_i}\} \le s_{j_i}$, and, if $h \neq 0$, then $\min\{s_{j_0}, s_{j_h}\} \le s_{j_0}$.
The integral is equal for every $h \in \{0,\dotsc,k\}$, so that the expression equals
  \begin{align*}
  (k+1) &\int_{T_0} \sum_{j_0=1}^n \sum_{j_1=1}^n \cdots \sum_{j_k=1}^n \biggl(\prod_{i=0}^k \frac{y_{j_i}^{\wspt}(t_i)}{s_{j_i}} \biggr)\biggl( \prod_{i=1}^k s_{j_i} \biggr)\,\mathrm d (t_0,\dotsc,t_k) \\
  &= (k+1) \int_0^\infty \int_0^{t_0} \cdots \int_0^{t_0} \sum_{j_0=1}^n \frac{y_{j_0}^{\wspt}(t_0)}{s_{j_0}} \sum_{j_1=1}^n \cdots \sum_{j_k=1}^n \prod_{i=1}^k y_{j_i}^{\wspt}(t_i) \,\mathrm d t_k \cdots \mathrm d t_1\,\mathrm d t_0 \\
  &= (k+1) \sum_{j_0=1}^n \frac{1}{s_{j_0}} \int_0^\infty y_{j_0}^{\wspt}(t_0) \int_0^{t_0} \cdots \int_0^{t_0} \prod_{i=1}^k \underbrace{\sum_{j_i=1}^n y_{j_i}^{\wspt}(t_i)}_{\le 1}\,\mathrm d t_k \cdots \mathrm d t_1 \,\mathrm d t_0 \\
  &\le (k+1) \sum_{j=1}^n \frac{w_j}{p_j} \int_{0}^{\infty} y_j^{\wspt}(t) \cdot t^k \,\mathrm d t = (k+1) L \le (k+1) \wknorm{\vec w}{k}{\vec C^{\opt}(\vec p, \vec w) }^k.
 \end{align*}
 The last inequality is actually an equality because if $y_{j_0}^{\wspt}(t_0) = 1$, then the machine will be fully used at any time~$t_i \le t_0$. However, this is not necessary for our proof.
 The theorem follows from the proven inequality by taking the $k$th root.
\end{proof}

We will prove \cref{thm:det-k-norm} by comparing the completion times resulting from the $b$-scaling algorithm to the completion times in the \wrr-schedule for a modified instance. 
Let $(\vec p, \vec w)$ be a given instance. Assume we are considering the $b$-scaling algorithm for some fixed offset~$\xi$. (For the deterministic case, it suffices to consider $\xi = 0$, but we will also need the following result for the analysis of the randomized case.)
For $j \in [n]$, we define new processing times
\begin{align}\label{eq:modified-instances}
\bar p_j \coloneqq w_j \,b^{\lceil \log_b(p_j / w_j) - \xi \rceil + \xi}
\quad  \text{ and } \quad 
p_j' \coloneqq \tfrac{b-\gamma}{b-1}\, \bar p_j \quad \text{for all $j \in [n]$,}
\end{align}
and consider the modified instances $(\bar{\vec{p}}, \vec{w})$ as well as $(\vec{p}', \vec{w})$. The processing times $\bar{\vec{p}}$ are rounded up such that all jobs that are completed by the $b$-scaling algorithm in round $q_j$ have the same maximal length compatible with that round. The processing times $\vec{p}'$ correspond to the total time that the $b$-scaling algorithm spends on every job in the instance $(\bar{\vec{p}}, \vec{w})$. 

\begin{lemma}
\label{lem:scaling-rr}
The completion times $C_j^{\alg}$ for the $b$-scaling algorithm with any $\xi \in [0,1]$, and~$\sigma \in \mathcal{S}_n$ satisfy $C^{\alg}_j(\vec{p}, \vec w) \le C_j^{\wrr}(\vec p', \vec w)$.
\end{lemma}

The following proof shows that all jobs completed in some round~$q$ by the $b$-scaling algorithm finish at the end of the round in the WRR schedule for the inflated instance.

\begin{proof}
 For $j \in [n]$ let $s_j = p_j/w_j$. We assume that $s_1 \le \cdots \le s_n$. 
 In the $b$-scaling algorithm all jobs~$j$ with the same value $q_j \coloneqq \lceil \log_b(s_j) - \xi\rceil$ finish in the same round. Since increasing the processing time of a job~$j$ from~$p_j$ to~$\bar{p}_j$ does not change this value, each job still finishes in the same round, but each job has the maximal processing time to be completed in that round.
 Hence, the completion time $C^{\alg}_j(\bar{\vec{p}}, \vec{w})$ of the instance where processing times $\bar{p}_j$ are considered can only be larger than that of the original instance, so we have $C^{\alg}_j(\vec{p}, \vec{w}) \leq C^{\alg}_j(\bar{\vec{p}}, \vec{w})$.

 Now we show that $C^{\alg}_j(\bar{\vec p}, \vec w) \le C_j^{\wrr}(\vec p', \vec w)$ for all jobs~$j$. This is similar to the proof of \cite[Lemma~22]{JSSgWW25}. 
 The completion time of $j$ in the $b$-scaling algorithm for $\bar{\vec p}$ and $\vec w$ is bounded by the end of its round, i.e.,
 \begin{align*}
  C^{\alg}_j(\bar{\vec p}, \vec w) &\le \sum_{j'=1}^j \sum_{i=-\infty}^{q_{j'}} w_{j'} (b^{i+\xi} - \gamma b^{i-1+\xi}) + \sum_{j'=j+1}^n \sum_{i=-\infty}^{q_j} w_{j'} (b^{i+\xi} - \gamma b^{i-1+\xi}) \\
  &= \sum_{j'=1}^j w_{j'} (b-\gamma) \sum_{i=-\infty}^{q_{j'}-1} b^{i+\xi} + \sum_{j'=j+1}^n w_{j'} (b-\gamma) \sum_{i=-\infty}^{q_j-1} b^{i+\xi}\\ 
  &= \sum_{j'=1}^j \frac{b-\gamma}{b-1} \bar p_{j'} + \sum_{j'=j+1}^n \frac{w_{j'}}{w_j} \frac{b-\gamma}{b-1} \bar p_j \\
  &= \sum_{j'=1}^j p_{j'}' + \sum_{j'=j+1}^n w_{j'} \frac{p_j'}{w_j} \\
  &= \sum_{j'=1}^n w_{j'} \min\{s'_{j'}, s'_j\} \stackrel{\eqref{eq:wrr-completion-time}}{=} C_j^{\wrr}(\vec p', \vec w),
 \end{align*}
 where $s'_j \coloneqq p'_j / w_j$ are the Smith ratios of the instance with processing times $\vec{p}'$.
\end{proof}

With this, we are ready to prove \cref{thm:det-k-norm}.

\begin{proof}[Proof of \cref{thm:det-k-norm}]
Let $b > 1$, and assume further that $s_1 \le \cdots \le s_n$. 
By \cref{lem:scaling-rr}, $C^{\alg}_j(\vec p, \vec w) \le C_j^{\wrr}(\vec{p}', \vec w)$ for every $j \in [n]$, so that $\wknorm{\vec w}{k}{\vec C^{\alg}(\vec p, \vec w)} \le \wknorm{\vec w}{k}{\vec C^{\wrr}(\vec p', \vec w)}$. Also, by \cref{thm:round-robin}, $\wknorm{\vec w}{k}{\vec C^{\wrr}(\vec p', \vec w)} \le (k+1)^{\nicefrac{1}{k}} \wknorm{\vec w}{k}{\vec C^\opt(\vec p', \vec w)}$ for every $k \in \N$. It thus remains to be shown that $\wknorm{\vec w}{k}{\vec C^\opt(\vec p',\vec w)} \le \frac{b(b-\gamma)}{b-1} \wknorm{\vec w}{k}{\vec C^\opt(\vec p, \vec w)}$. To this end, consider an optimal schedule~$\opt(\vec p, \vec w)$. For all $j \in [n]$, since $p_j' \le \frac{b-\gamma}{b-1} \, b \, p_j$, we have $C_j^{\opt(\vec p, \vec w)}(\vec p', \vec w) \le \frac{b-\gamma}{b-1} \cdot b \cdot C_j^\opt(\vec p, \vec w)$. Consequently,$\wknorm{\vec w}{k}{\vec C^\opt(\vec p', \vec w)} \le \wknorm{\vec w}{k}{\vec C^{\opt(\vec p, \vec w)}(\vec p', \vec w)} \le \frac{b-\gamma}{b-1} \cdot b \cdot \lVert \vec C^\opt(\vec p, \vec w)\rVert_{k, \vec{w}}$.
This concludes the proof that the deterministic $b$-scaling algorithm is $(\frac{b(b-\gamma)}{b-1}(k+1)^{\nicefrac{1}{k}})$-competitive.
Optimizing this over $b > 1$ yields $b = 1 + \sqrt{1-\gamma}$, for which we obtain
\[\wknorm{\vec w}{k}{\vec C^{\alg}(\vec p, \vec w) } \le (k+1)^{\nicefrac{1}{k}} \bigl(2-\gamma + 2\sqrt{1-\gamma}\bigr) \wknorm{\vec w}{k}{\vec{C}^\opt(\vec p, \vec w) }.\qedhere\]
\end{proof}

We proceed with the randomized $b$-scaling algorithm.
The randomized algorithm draws a random permutation uniformly from $\mathcal{S}_n$ and a random offset~$\Xi$ uniformly distributed on $[0,1]$. To bound its competitive ratio, we use the same proof strategy as in the deterministic case, by rounding the processing times as in~\eqref{eq:modified-instances} for every realization~$\xi$ of~$\Xi$ and then comparing to the weighted round-robin schedule for the instance $\vec{p}'$. 
We bound the impact of this rounding on the optimum in expectation in the following lemma.

\begin{lemma}\label{lem:rounding-random}
Let $k \in \mathbb{N}$, $\vec p, \vec w \in \mathbb{R}^n_{> 0}$, and $\bar{\vec p}$ as in \eqref{eq:modified-instances}. Then, we have 
\[\mathbb{E}_{\xi \sim \mathcal{U}[0,1]} \bigl[\Vert \vec C^{\opt(\vec{p}, \vec{w})}(\bar{\vec p}, \vec w)\Vert_{k, \vec w}\bigr] \leq \biggl(\frac{b^k-1}{k \ln b}\biggr)^{\nicefrac{1}{k}} \Vert \vec C^\opt(\vec p, \vec w) \Vert_{k, \vec w},\]
where $C^{\opt(\vec{p}, \vec{w})}_j (\bar{\vec p}, \vec w)$ is the completion time of job~$j$ if the jobs with length $\bar{\vec{p}}$ are scheduled in the order of an optimal solution for the instance $(\vec{p}, \vec{w})$.
\end{lemma}

\begin{proof}
Without loss of generality, we may assume that the jobs are numbered so that they appear in the order $1,2,\dots,n$ in the optimal schedule minimizing~$\Vert \vec C(\vec p, \vec w) \Vert_{k, \vec w}$.
For $j \in [n]$, the factor by which the processing times are inflated is
\begin{equation*}
\alpha_j\coloneqq\frac{\bar p_j}{p_j} = b^{\lceil \log_b(p_j/w_j) - \xi\rceil - (\log_b(p_j/w_j) - \xi)}.
\end{equation*}
We then obtain for all $j \in [n]$ that
\begin{align*}
\mathbb{E}_{\xi \sim \mathcal{U}}\bigl[ \alpha_j^k\bigr] &= \int_{0}^1 b^{ k(\lceil \log_b(p_j/w_j) - \xi\rceil - (\log_b(p_j/w_j) - \xi))} \, \mathrm{d}\xi 
= \int_{\log_b(p_j/w_j)-1}^{\log_b(p_j/w_j)} b^{k(\lceil t\rceil - t)} \, \mathrm{d}t \\
&= \int_0^1 b^{k (\lceil t\rceil - t)} \, \mathrm{d}t
= \int_0^1 b^{kt} \,\mathrm{d}t
= \frac{b^k-1}{k \ln b}.
\end{align*}
Here, for the third equality, we used that the function $b^{k(\lceil t \rceil - t)}$ is $1$-periodic.

Now, for each $j \in [n]$, define the corresponding inflation in the completion times by
\[
\beta_j\coloneqq
\frac{C_j^{\opt(\vec p, \vec w)}(\bar{\vec p}, \vec w)}{C_j^{\opt}(\vec p, \vec w)}
=\frac{\sum_{l\le j} \alpha_l \,p_l}{\sum_{i \leq j} p_i}
= \sum_{l \leq j} \lambda_l \alpha_l,
\quad
\text{where } \lambda_{l} \coloneqq \frac{p_l}{\sum_{i \le j} p_i}.
\]
So, $\beta_j$ is a convex combination of the values $\alpha_{l}$, $l \in [j]$.
Since $x\mapsto x^k$ is convex, by Jensen's inequality,
$\beta_j^k = \bigl(\sum_{l \leq j} \lambda_l \alpha_l\bigr)^k \leq \sum_{l \leq j} \lambda_l \alpha_l^k$.
In expectation, we obtain
$\mathbb E_{\xi \sim \mathcal{U}[0,1]}\bigl[\beta_j^k\bigr] \le \frac{b^k-1}{k\ln b}$.
Now,
\[
\Vert \vec{C}^{\opt(\vec p, \vec w)} (\bar{\vec p}, \vec{w}) \Vert_{k,\vec w}^k
=
\sum_{j = 1}^n w_j \, \bigl(C^{\opt (\vec{p}, \vec{w})}_j(\bar{\vec{p}}, \vec w)\bigr)^k 
=\sum_{j = 1}^n w_j \, \beta_j^k \, \bigl(C_j^{\opt}(\vec p, \vec w)\bigr)^k.
\]
Since $t\mapsto t^{\nicefrac{1}{k}}$ is concave, another application of Jensen's inequality yields
\begin{align*}
\mathbb E &\bigl[\Vert \vec{C}^{\opt(\vec p, \vec w)} (\bar{\vec{p}}, \vec w)\Vert_{k,\vec w}\bigr]
\le
\left(\sum_{j \in [n]} w_j \, \bigl( C^{\opt}_j (\vec{p}, \vec{w}) \bigr)^k\,\mathbb E\bigl[\beta_j^k\bigr]\right)^{\!\!\nicefrac{1}{k}} \\
&\le
\left(\frac{b^k-1}{k\ln b}\right)^{\! \nicefrac{1}{k}}
\left(\sum_{j \in [n]} w_j \,\bigl( C^{\opt}_j (\vec{p}, \vec{w}) \bigr)^k \right)^{\nicefrac{1}{k}} 
= \left(\frac{b^k-1}{k\ln b}\right)^{\! \nicefrac{1}{k}} \Vert \vec{C}^{\opt} (\vec{p}, \vec{w}) \Vert_{k,\vec w}.
\qedhere
\end{align*}
\end{proof}

We can now prove our second main result of this section.

\begin{theorem} \label{thm:rand-k-norm}
 Let $k \in \mathbb{N}$ and $\gamma \in [0,1]$. The randomized $b$-scaling algorithm has a competitive ratio of at most $\bigl(\frac{k+1}{k}\cdot\frac{b^k-1}{\ln b}\bigr)^{\!\nicefrac{1}{k}} \cdot \frac{b-\gamma}{b-1}$ for the weighted $k$-norm of job completion times.
\end{theorem}

\begin{proof}
Let $(\vec{p}, \vec{w})$ be a given instance. For fixed $b > 1$, the $b$-scaling algorithm draws an offset~$\xi \sim \mathcal{U}[0,1]$ uniformly at random from the unit interval. For this fixed realization of $\xi$, we can define modified instances with the processing times given in~\eqref{eq:modified-instances}. 
Then, \cref{lem:scaling-rr} gives $C^{\alg}_j (\vec{p}, \vec{w}) \leq C_j^{\wrr} (\vec{p}', \vec{w})$ for all $j$.
Hence, we obtain
\[
\wknorm{\vec w}{k}{\vec C^{\alg}(\vec p, \vec w)} \le \wknorm{\vec w}{k}{\vec C^{\wrr}(\vec p', \vec w)} \le (k+1)^{\nicefrac{1}{k}} \wknorm{\vec w}{k}{\vec C^\opt(\vec p', \vec w)},
\]
where we use \cref{thm:round-robin} in the last inequality.
Since the optimum for the instance $(\vec{p}', \vec{w})$ can only be better than scheduling the jobs of this instance in the optimal order for the original processing times, we obtain
\[
    \lVert \vec{C}^\opt(\vec p', \vec w) \rVert_{k, \vec{w}}
    \leq 
    \lVert \vec{C}^{\opt(\vec{p}, \vec{w})}(\vec p', \vec w) \rVert_{k, \vec{w}}
    =
    \frac{b - \gamma}{b - 1} \lVert \vec{C}^{\opt(\vec{p}, \vec{w})}(\bar{\vec{p}}, \vec w) \rVert_{k, \vec{w}}
    .
\]
Combining this with \cref{lem:rounding-random} yields
\[
\E_{\xi \sim \mathcal{U}[0,1]} \bigl( \wknorm{\vec w}{k}{\vec C^{\alg}(\vec p, \vec w)} \bigr)
\leq (k+1)^{\nicefrac{1}{k}} \frac{b - \gamma}{b-1} \biggl(\frac{b^k-1}{k \ln b}\biggr)^{\nicefrac{1}{k}} \wknorm{\vec w}{k}{\vec{C}^\opt(\vec p, \vec w)}.\qedhere
\]
\end{proof}

\section{Tight Analysis of Deterministic \texorpdfstring{$b$}{b}-Scaling for \texorpdfstring{$k=1$}{k=1}}\label{sec:deterministic}

In this section, we compute the tight competitive ratio of the deterministic $b$-scaling algorithm for total weighted completion time for any fixed $\gamma \in [0,1]$ and $b > 1$.
Our analysis follows the approach used by Jäger et al.~\cite{JSSgWW25} for the case $\gamma = 0$. First, we define an over-estimator function~$F$ that allows us to upper-bound the objective value~$\norm{\vec{C}^{\alg}(\vec p, \vec w)}_{\vec w}$ of the $b$-scaling algorithm by a function $U(\vec{p}, \vec{w})$. In a second step, the ratio $U(\vec{p}, \vec{w}) / \norm{\vec{C}^{\opt} (\vec{p}, \vec{w})}_{\vec w}$ is bounded by a constant depending on the scaling factor~$b$ for all instances~$(\vec{p}, \vec{w})$. Although the dependence on the recall factor~$\gamma$ requires the definition of a new over-estimator function~$F$, the second step still works analogously to the analysis of Jäger et al.

To find a suitable overestimator function, we consider the \emph{weighted mutual delay} between jobs. 
To this end, we define $D_{kj}$ as the amount of time spent processing job $k$ before job $j$ has been completed. The weighted mutual delay of two jobs~$j,k \in [n]$ is
\begin{equation}
    \Delta_{jk} \coloneqq \begin{cases}
        w_j D_{jj} \quad &\text{if } j=k,\\
        w_j D_{kj} + w_k D_{jk} \quad &\text{if } j\neq k.
    \end{cases}\label{eq:weigted-delay}
\end{equation}
Then, we can express the objective value of the $b$-scaling algorithm as
\begin{align}\label{eq:det elq sum wmd}
    \norm{\vec{C}^{\alg} (\vec{p},\vec{w})}_{\vec w}
    = \sum_{j=1}^n w_j C^{\alg}_j (\vec p, \vec w)
    = \sum_{j=1}^n w_j \sum_{k=1}^n D_{kj}
    = \sum_{1\leq j \leq k \leq n} \Delta_{jk}.
\end{align}

Job~$j$ is completed by the deterministic $b$-scaling algorithm in round~$q_j = \lceil \log_b (s_j) \rceil \leq \lfloor \log_b (s_j) \rfloor + 1$.
A full run of job $j$ in round $i$ takes $w_j(b^i-\gamma b^{i-1})$ units of processing because it retains progress from the preceding round. Summing runs until the first job of a pair finishes gives different final-round contributions according to whether the two jobs finish in the same round. We define the overestimator function $F\colon \{(s, s') \in \R^2_{> 0} \mid s \leq s' \} \to \R_{\geq 0}$ as
\begin{equation}\label{eq:overestimator}
    F(s,s') = 
    \begin{cases} 
    \bigl( \frac{2(1-\gamma)}{b-1} + \frac{\gamma}{b} \bigr) b^{\lfloor \log_b s\rfloor + 1}+ s' &\text{if } \lfloor \log_b(s) \rfloor = \lfloor \log_b(s') \rfloor
    ,\\
    \bigl( \frac{2(1-\gamma)}{b-1} + 1 \bigr) b^{\lfloor \log_b s \rfloor + 1} + s &\text{if } \lfloor \log_b(s) \rfloor < \lfloor \log_b(s') \rfloor
    \end{cases}
\end{equation}
such that
$
    \sum_{1 \leq j \leq k \leq n} \Delta_{jk} \leq \sum_{1 \leq j \leq k \leq n} w_j w_k F\bigl(\min(s_j, s_k), \max(s_j, s_k)\bigr) \eqqcolon U(\vec{p}, \vec{w})
$.
The following lemma proves that $U(\vec p, \vec w)$ is indeed an upper bound on the objective function of the algorithm, as well as that for this upper bound, the worst-case ratio always occurs for an instance where all Smith ratios are integer powers of $b$. 

\begin{restatable}{lemma}{overestimator}\label{lem:overestimator}
    For every instance $(\vec{p}, \vec{w})$, 
    \begin{enumerate}
        \item we have $\norm{\vec C^{\alg} (\vec p, \vec w)}_{\vec w} \leq U(\vec{p}, \vec{w})$;
        \item there exists an instance $(\vec{p}', \vec{w})$ with $p'_j = w_j b^{q_j}$ for some $q_j \in \N_0$ for all $j \in [n]$, such that
        $U(\vec p, \vec w) / \norm{\vec C^{\opt} (\vec p, \vec w)}_{\vec w} \leq U(\vec p', \vec w) / \norm{\vec C^{\opt} (\vec p', \vec w)}_{\vec w}$.
    \end{enumerate}
\end{restatable}

Intuitively, $w_j w_k F(s_j, s_k)$ accounts for the weighted mutual delay of two jobs~$j, k$ when within each round, jobs finish in the (worst possible) reverse Smith order and a job~$j$ whose Smith ratio is an integral power of $b$ only finishes in the next round, as if it had Smith ratio $s_j + \varepsilon$. For this overestimator, the worst possible case is that all Smith ratios are integer powers of $b$ (representing the bad case for the actual weighted delay where all Smith ratios are of the form $b^\ell + \varepsilon$ for $\ell \in \mathbb Z$). Appendix~\ref{apx:proofs:deterministic} gives the full proof.

To bound the competitive ratio, we can focus on the total weight~$x_\ell$ of the jobs with Smith ratio~$b^\ell$, which are completed in round $\ell$, and bound the ratio $U(\vec p, \vec w)/\lVert \vec C^{\opt} (\vec p, \vec w)\rVert_{\vec w}$ in terms of a quotient of quadratic forms in $\vec x$. Following Jäger et al.~\cite{JSSgWW25}, we define for a given $L \in \N_0$ the symmetric $((L+1) \times (L+1))$-matrices $\vec{A}_L \coloneqq \bigl( \frac{1}{2} b^{\min(\ell, m)} \mathds{1}_{\ell \neq m}\bigr)_{0 \leq \ell, m \leq L}$ and $\vec{B}_L \coloneqq \bigl(\frac{1}{2} b^{\min(\ell, m)} \bigr)_{0 \leq \ell, m \leq L}$. Similar to \cite[Lemma~5]{JSSgWW25}, we obtain the following lemma. Its full proof is deferred to Appendix~\ref{apx:proofs:deterministic}.
\begin{restatable}{lemma}{deterministicquadraticforms}\label{lem:deterministic:quadratic-forms}
    For any instance $(\vec{p}, \vec{w})$ there exists $L \in \N_0$ and $\vec{x} \in \R^{\{0, \dotsc, L\}}$ such that
    \[
        \frac{\norm{\vec{C}^{\alg} (\vec p, \vec w)}_{\vec w}}{\norm{\vec{C}^{\opt} (\vec p, \vec w)}_{\vec w}}
        \leq
        \frac{U(\vec p, \vec w)}{\wnorm{\vec C^{\opt}(\vec p, \vec w)}} \le
        \biggl( \frac{2(1-\gamma)}{b-1} + \frac{\gamma}{b} \biggr) b + 1 + (b-\gamma) \cdot \frac{\vec{x}^\top \vec{A}_L \vec{x}}{\vec{x}^\top \vec{B}_L \vec{x}}
        .
    \]
\end{restatable}

It can be easily checked that $\vec{B}_L$ is positive definite. Hence, it has a Cholesky decomposition $\vec{B}_L = \vec{Y}_L^{\top} \vec{Y}_L$. Finally, the ratio of the quadratic forms can be bounded by the largest eigenvalue of the matrix $\vec{Z}_L \coloneqq \vec{Y}^{-\top}_L \vec{A}_L \vec{Y}^{-1}_L$.
\begin{equation}\label{eq:det:eigenvalues:quadratic-forms}
    \frac{\vec{x}^\top \vec{A}_L \vec{x}}{\vec{x}^\top \vec{B}_L \vec{x}} \leq \lambda_{\max}(\vec{Z}_L) \leq \frac{2 (\sqrt b - 1)}{b-1},
\end{equation}
where the upper bound for the maximal eigenvalue~$\lambda_{\max}(\vec Z_L)$ is computed in \cite[Theorem~6]{JSSgWW25}. 

\begin{theorem}\label{thm:deterministic:b-scaling}
    The deterministic $b$-scaling algorithm is $\bigl(1 + \frac{2b^{3/2}}{b-1} + \gamma \frac{1 - 2 \sqrt{b} - b}{b - 1}\bigr)$-competitive for minimizing the weighted sum of completion times.
    If $\gamma < 1$, this ratio is minimized for $b = \frac{3-\gamma + \sqrt{(3-\gamma)^2 - 4\gamma}}{2}$.
\end{theorem}

\begin{proof}
    Combining \cref{lem:deterministic:quadratic-forms} and the inequality~\eqref{eq:det:eigenvalues:quadratic-forms}, we obtain 
    \begin{align*}
        \frac{\norm{\vec{C}^{\alg} (\vec p, \vec w)}_{\vec w}}{\wnorm{\vec{C}^{\opt} (\vec p, \vec w)}} &\leq \biggl( \frac{2(1-\gamma)}{b-1} + \frac{\gamma}{b} \biggr) b + 1 + (b-\gamma) \cdot \lambda_{\max}(\vec{Z}_L) \\
        &\leq \biggl( \frac{2(1-\gamma)}{b-1} + \frac{\gamma}{b} \biggr) b + 1 + (b-\gamma) \cdot \frac{2 (\sqrt b - 1)}{b-1}
        \\
        &=
        1 + \frac{2b^{\frac{3}{2}}}{b-1} + \gamma \frac{1 - 2 \sqrt{b} - b}{b - 1}.
    \end{align*}
    For fixed $\gamma \in [0, 1)$, the minimum of this ratio can be found using basic calculus. It is attained for $b = \frac{3-\gamma + \sqrt{(3-\gamma)^2 - 4\gamma}}{2}$, yielding the claimed competitive ratio.
\end{proof}

\Cref{fig:detratioofb} in \cref{apx:proofs:deterministic} depicts the competitive ratio of the $b$-scaling strategy as a function of $b$, \cref{subfig:competitive-ratio} depicts in \colortwoname the competitive ratio for the optimal scaling factor~$b$, and \cref{subfig:scaling-factor} depicts the optimal scaling factor~$b$ itself as a function of the recall factor $\gamma \in [0, 1)$. For $\gamma = 0$, we obtain the optimal $b = 3$ and the competitive ratio $1 + 3 \sqrt{3}$, which matches the results of Jäger et al.~\cite{JSSgWW25}. For $\gamma \to 1$, we have $b \to 1$ and the competitive ratio converges to 2, which coincides with the competitive ratio of the round-robin method. In fact, when $b \to 1$, jobs are always processed for infinitesimally small times while all progress is retained and, thus, the $b$-scaling algorithm approaches the round-robin method.

Finally, we prove that the competitive ratio of the $b$-scaling algorithm is tight for every $\gamma \in [0, 1)$, again following closely the analysis of Jäger et al.~\cite{JSSgWW25} for the case of $\gamma = 0$. The main idea is to construct a sequence of instances where the ratio of the quadratic forms $\vec{x}^\top \vec{A}_L \vec{x} / \vec{x}^\top \vec{B}_L \vec{x}$ approaches the largest eigenvalue of $\vec{Z}_L$. 
We achieve this by a sequence of instances in which the weight is distributed over these groups of jobs such that $\vec{x}$ is arbitrarily close to an eigenvector corresponding to the largest eigenvalue of~$\vec{Z}_L$. The full proof is again deferred to Appendix~\ref{apx:proofs:deterministic}.

\begin{restatable}{theorem}{deterministictightness}\label{thm:deterministic:tightness}
    For all $b > 1$, there is a sequence of unit-weight instances $(\vec{p}_L, \vec 1)_{L \in \N}$ with
    \[
        \lim_{L \to \infty}
        \frac{\norm{\vec C^{\alg} (\vec{p}_L, \vec 1)}_{\vec 1}}{\norm{\vec C^{\opt} (\vec{p}_L, \vec 1)}_{\vec 1}} = 
        1 + \frac{2b^{3/2}}{b-1} + \gamma \frac{1 - 2 \sqrt{b} - b}{b - 1}.
    \]
\end{restatable}

\section{Tight Analysis of Randomized \texorpdfstring{$b$}{b}-Scaling for \texorpdfstring{$k=1$}{k=1}}\label{sec:random}

We generalize the analysis of \cite{JSSgWW25} of the randomized $b$-scaling algorithm to arbitrary recall factors~$\gamma \in [0,1]$.
We can easily compute in which round $q_j$ a job~$j$ is completed, which is the first round in which the target progress $w_j b^{q_j + \Xi}$ exceeds the processing time, i.e.,
\begin{align*}
    p_j \leq w_j b^{q_j+\Xi} \quad \iff \quad s_j \leq b^{q_j + \Xi} \quad \iff \quad \log_b s_j - \Xi \leq q_j.
\end{align*}
Thus, the job is finished in round $q_j(\Xi) = \left\lceil \log_b s_j - \Xi \right\rceil$.

To prove our bound, we define an over-estimator for the expected weighted mutual delay of jobs, see \cref{eq:weigted-delay}. To this end, we consider the function $f \colon [1,b] \rightarrow \mathbb{R}$ with
\begin{align}
    f(\alpha) \coloneqq \frac{1 + \alpha}{2} + \frac{2 - \frac{\gamma}{b} - \gamma}{\ln b} + \frac{\alpha - 1}{2 \ln b} \biggl(1 - \frac{\gamma}{b} - \ln \alpha \biggr). 
    \label{eq:f-rand}
\end{align}

\begin{restatable}{lemma}{randoverestimator}\label{lem:rand:overestimator}
    Let $f$ be defined as in \cref{eq:f-rand}.
    Then $f$ is positive and increasing, and for all $j, k$ with $s_j \leq s_k$ it holds
    \begin{align}\label{lem:overestimator ran on Delta}
         \mathbb{E}[\Delta_{jk}] \leq w_j w_k s_j \cdot f\biggl(\min\biggl\{b, \frac{s_k}{s_j}\biggr\}\biggr).
    \end{align}
\end{restatable}
For $1\le s_k/s_j\le b$, the shared random offset separates the completion rounds of the two jobs with probability $\log_b(s_k/s_j)$. For $s_k/s_j\ge b$, the jobs always finish in distinct rounds. Conditioning on the offset and averaging over the two relative job orders gives the bound in terms of $f$. The detailed calculation is in Appendix~\ref{apx:proofs:random}.

Let us relabel the jobs in non-decreasing order of their Smith ratios, i.e., $s_1 \leq \ldots \leq s_n$.
Using the previous lemma as well as the linearity of the expected value, we obtain
\begin{align}\label{eq:upper bound for randomized strat}
\begin{split}
    \mathbb{E}\left[\norm{\vec{C}^{\ralg}(\vec{p}, \vec{w})}_{\vec{w}}\right]
    &\overset{(\ref{eq:det elq sum wmd})}{=} \mathbb{E} \bigg[\sum_{1 \leq j \leq k \leq n}  \Delta_{jk}\bigg]
    = \sum_{1 \leq j \leq k \leq n} \mathbb{E} [\Delta_{jk}]\\
    &\overset{(\ref{lem:overestimator ran on Delta})}{\leq} \sum_{1 \leq j \leq k \leq n} w_j w_k s_j \cdot f \biggl(\min \biggl\{b, \frac{s_k}{s_j}\biggr\}\biggr) 
    \eqqcolon U(\vec p, \vec w).
\end{split}
\end{align}

In the deterministic strategy, the over-estimator used that, in the worst case, all processing lengths are infinitesimally larger than a power of $b$, so that jobs could be grouped according to that power. For the randomized algorithm, this simple grouping is not possible. To be able to apply similar techniques nonetheless, we group the jobs into finer groups with geometric processing time intervals and let the base~$\beta$ approach 1.

\begin{restatable}{lemma}{ratioofquadsrand}\label{lem:ratio_of_quads_rand}
    Let $K \in \mathbb{N}_{>0}$ and $\beta \coloneqq b^{\nicefrac{1}{K}}$.
    For any instance $I = (\vec p,\vec w)$ there exists $L \in \mathbb{N}$ and a vector $\vec x \in \mathbb{R}^{\{0,\ldots,L\}}_{>0}$ such that
    \begin{align*}
        \frac{\mathbb{E} \bigl[ \norm{\vec{C}^{\ralg} (\vec{p}, \vec{w})}_{\vec{w}}\bigr]}{\norm*{\vec{C}^{\opt} (\vec{p}, \vec{w})}_{\vec{w}}} 
        \leq \beta \cdot \biggl(f(\beta) + \frac{\vec x^\top \vec A_L \vec x}{\vec x^\top \vec B_L \vec x}\biggr),
    \end{align*}
    where $\vec A_L \coloneqq \left(\frac{1}{2} a_{|m-\ell|} \beta^{\min(\ell,m)}\right)_{0\leq \ell,m \leq L}$ with $a_i \coloneqq f(\beta^{\min(K, i+1)}) - f(\beta)$ for $i \in \{0,\ldots, L\}$ and $\vec B_L \coloneqq \biggl(\frac{1}{2} \beta^{\min(\ell,m)}\biggr)_{0\leq \ell,m \leq L}$.
\end{restatable}

Similarly to the deterministic case and the work of Jäger et al.~\cite{JSSgWW25}, we can bound the quadratic form from \cref{lem:ratio_of_quads_rand} using eigenvalues and obtain the following competitive ratio.

\begin{restatable}{theorem}{compratiorand} \label{thm:comp_ratio_rand}
    For every $b > 1$, the randomized $b$-scaling algorithm is $\bigl(\frac{\sqrt b (1-\gamma) + 2b - 1 - \gamma}{\sqrt{b}\ln b}\bigr)$-competitive for minimizing the weighted sum of completion times.
\end{restatable}

For a fixed resolution $K$, the quotient in \cref{lem:ratio_of_quads_rand} is bounded by the largest eigenvalue of a matrix whose Toeplitz block has diagonal coefficients $t_0,\ldots,t_{K-1}$. The spectral estimate of Jäger et al.~\cite{JSSgWW25} bounds this eigenvalue by $t_0+2\sum_{i=1}^{K-1}t_i$. As $K \to \infty$, this converges to the stated ratio. Appendix~\ref{apx:proofs:random} derives the coefficients and evaluates these limits.

The competitive ratio from \cref{thm:comp_ratio_rand} is plotted as a function of~$b$ in \cref{fig:randratioofb}, and it is depicted for the optimal~$b$ as a function of the recall factor~$\gamma$ in \colorthreename in \cref{subfig:competitive-ratio}. The optimal scaling factor~$b$ is shown in \cref{subfig:scaling-factor}. Again, this matches the bound from Jäger et al.~\cite{JSSgWW25} for~$\gamma = 0$ and converges for $\gamma \to 1$ to round-robin's competitive ratio~$2$.

Finally, we can construct a sequence of instances with unit weight jobs of processing times~$\beta^L$ for increasing resolutions~$K$ to prove the tightness of our result.

\begin{restatable}{theorem}{tightnessrand}\label{thm:tightness-rand}
    For $b > 1$, there exists a sequence of instances $(\vec p_L)_{L \in \mathbb{N}}$ for minimizing the sum of completion times such that 
    \begin{equation} \label{eq:rand_ratio}
        \lim_{L \rightarrow\infty}\frac{\mathbb{E}\bigl[\norm{\vec{C}^{\ralg} (\vec{p}_L, \vec{1})}_{\vec{1}}\bigr]}{\norm*{\vec{C}^{\opt} (\vec{p}_L, \vec{1})}_{\vec{1}}} 
        = \frac{\sqrt b (1-\gamma) + 2b - 1 - \gamma}{\sqrt{b}\ln b}.
    \end{equation}
\end{restatable}

Appendix~\ref{apx:proofs:random} gives the full proof.
To get the best performance for a given $\gamma \in [0,1)$, we optimize the ratio over $b > 1$ obtaining a unique minimizer.

\begin{restatable}{lemma}{uniquesolution} \label{lem:unique-solution}
 If $\gamma < 1$, the right-hand side of \cref{eq:rand_ratio} has a unique minimizer $b^* > 1$.
\end{restatable}

\section{Total Weighted Completion Time and Parallel Machines}\label{sec:random-assignment}

In this \lcnamecref{sec:random-assignment}, we analyze the following randomized online algorithm for identical parallel machines and the total weighted completion time. Jobs are assigned uniformly and independently at random to machines. On each machine, the assigned jobs are scheduled independently using the randomized $b$-scaling strategy.

\begin{restatable}{theorem}{thmrandomassignment}\label{thm:random-assignment}
 For every $b> 1$, there is a randomized algorithm for minimizing total weighted completion time that is $\smash{\bigl(\frac{3(\sqrt b (1-\gamma) + 2 b - 1 - \gamma)}{2\sqrt b \ln b}\bigr)}$-competitive.
\end{restatable}

\begin{proof}
 By \cref{thm:comp_ratio_rand}, the expected total weighted completion time of jobs assigned to some machine~$i$ under the algorithm is at most a factor of $\frac{\sqrt b (1-\gamma) + 2 b - 1 - \gamma}{\sqrt b \ln b}$ larger than the optimal total weighted completion time for the same set of jobs on a single machine, which is attained by ordering the jobs by non-decreasing Smith ratio (WSPT rule). Let $\vec C^{\rawspt}$ be the completion time vector under the algorithm that assigns jobs randomly to machines and then schedules the jobs assigned to each machine in WSPT order. By applying the bound above to every possible assignment and every machine, we can bound the expected objective value of our algorithm in terms of the expected objective value of the random-assignment WSPT rule:
 \begin{align*}
  &\E[\lVert \vec C^\ralg(\vec p, \vec w) \rVert_{\vec w}] \\
  &= \sum_{\vec a \in [m]^n}  m^{-n} \E[\lVert \vec C^{\ralg}(\vec p, \vec w) \rVert_{\vec w} \mid  j \text{ assigned to } a_j \text{ for all } j] \\
  &= \sum_{\vec a \in [m]^n} m^{-n} \sum_{i=1}^m \E[\lVert \vec C^{\ralg}(\vec p|_{\vec a^{-1}(i)}, \vec w|_{\vec a^{-1}(i)}) \rVert_{\vec w}] \\ 
  &\le \sum_{\vec a \in [m]^n} m^{-n} \sum_{i=1}^m \frac{\sqrt b (1-\gamma) + 2 b - 1 - \gamma}{\sqrt b \ln b} \cdot \lVert \vec C^{\wspt}(\vec p|_{\vec a^{-1}(i)}, \vec w|_{\vec a^{-1}(i)})\rVert_{\vec w} \\
  &= \sum_{\vec a \in [m]^n}  m^{-n} \frac{\sqrt b (1-\gamma) + 2 b - 1 - \gamma}{\sqrt b \ln b} \cdot \E[\lVert \vec C^{\rawspt}\rVert_{\vec w} \mid j \text{ assigned to } a_j \text{ for all } j] \\
  &= \frac{\sqrt b (1-\gamma) + 2 b - 1 - \gamma}{\sqrt b \ln b} \cdot \E[\lVert \vec C^{\rawspt}\rVert_{\vec w}].
 \end{align*}
 Schulz and Skutella~\cite[Theorem~3.8]{schulz02scheduling} showed that the expected objective value of the random-assignment WSPT rule is at most $\frac 3 2$ times the optimal objective value.
 The theorem is stated for the optimal non-preemptive schedule; however, for identical parallel machines, there is always a non-preemptive schedule that is optimal for the preemptive problem~\cite{McN59}.
 Hence, \[\E[\lVert \vec C^{\ralg}(\vec p, \vec w)\rVert_{\vec w}] \le \frac 3 2 \cdot \frac{\sqrt b (1-\gamma) + 2 b - 1 - \gamma}{\sqrt b \ln b} \cdot \lVert \vec C^{\opt}(\vec p, \vec w)\rVert_{\vec w}. \qedhere\]
\end{proof}

\section{Conclusion}

We introduced the paradigm of lossy preemption and provided a competitive analysis of the $b$-scaling strategy in the setting of non-clairvoyant scheduling. However, determining an optimal strategy in this setting remains an open problem. Apart from this, a natural direction is to extend our results to further scheduling settings such as release dates, precedence constraints, unrelated machines, or even polytope scheduling. Moreover, our assumption of proportional re-familiarization times would also be interesting for clairvoyant online scheduling or even offline scheduling with release dates. On the other hand, for non-clairvoyant scheduling, alternative models of lossy preemption could be considered, e.g., continuous temporal memory decay or recall factors that improve with each repetition.

\paragraph*{AI Disclosure}
We used ChatGPT (OpenAI) and Claude (Anthropic) to assist with the development of some proofs, the literature review, and proofreading. 
These tools materially affected \cref{thm:lower_bound,thm:round-robin,thm:rand-k-norm}. 
The authors verified the correctness and originality of all content including references. 

 \bibliography{forgetful}

\appendix
\section*{Appendix}
\crefalias{section}{appendix}

\section{Omitted proofs from \texorpdfstring{\cref{sec:deterministic}}{Section 5}}\label{apx:proofs:deterministic}

\hypertarget{proof:lem:overestimator}{}
\overestimator*

\begin{proof}
    We begin by proving that the over-estimator function~$F$ is non-decreasing in both arguments.
    First, fix $s' > 0$ and let $r' \coloneqq \lfloor \log_b(s') \rfloor$. Then, the function $t \mapsto F(t, s')$ is non-decreasing on the intervals $(0, b^{r'})$ and $[b^{r'}, s']$. For the breakpoint, we observe
    \begin{align*}
        \lim_{t \nnearrow b^{r'}} F(t, s') 
        &= \lim_{t \nnearrow b^{r'}} \biggl( \frac{2(1 - \gamma)}{b-1} + 1 \biggr)  b^{\lfloor \log_b t \rfloor + 1} + t 
        = \biggl( \frac{2(1 - \gamma)}{b-1} + 1 \biggr)  b^{r'} + b^{r'} 
        \\
        &= \biggl( \frac{2(1 - \gamma)}{b-1} + \frac{\gamma}{b} \biggr)  b^{r' + 1} + (1-b) \frac{2(1 - \gamma)}{b-1} b^{r'} + (1 - \gamma) b^{r'} + b^{r'} 
        \\
        &=  \biggl( \frac{2(1 - \gamma)}{b-1} + \frac{\gamma}{b} \biggr)  b^{r' + 1} + \gamma b^{r'}
        \\
        &\leq \biggl( \frac{2(1 - \gamma)}{b-1} + \frac{\gamma}{b} \biggr)  b^{r' + 1} + s' = F(b^{r'}, s'),
    \end{align*}
    where we used that $\gamma \leq 1$ in the last step. Second, fix $s > 0$ and let $r \coloneqq \lfloor \log_b (s) \rfloor$. The function $t' \mapsto F(s, t')$ is non-decreasing on $[s, b^{r+1})$ and on $[b^{r+1}, \infty)$. For the breakpoint, we observe
    \begin{align*}
        \lim_{t' \nnearrow b^{r+1}} F(s, t') 
        &= \biggl( \frac{2(1 - \gamma)}{b-1} + \frac{\gamma}{b} \biggr)  b^{r + 1} + b^{r+1}
        = \biggl( \frac{2(1 - \gamma)}{b-1} + 1 \biggr)  b^{r + 1} + \frac{\gamma}{b} b^{r+1}
        \\
        &\leq \biggl( \frac{2(1 - \gamma)}{b-1} + 1 \biggr)  b^{r + 1} + s = F(s, b^{r + 1}),
    \end{align*}
    where we used that $\gamma \leq 1$.

    We now proceed to prove the first statement of the lemma. In order to do this, we will prove $\Delta_{jk} \leq w_j w_k F(s_j, s_k)$ for all $j,k \in [n]$ with $s_j \leq s_k$.
    Let $j \in [n]$ and recall that $q_j = \lceil \log_b (s_j) \rceil$ so that $q_j \leq \lfloor \log_b (s_j) \rfloor + 1$ and $b^{q_j - 1} < s_j \leq b^{q_j}$. We have
    \begin{align*}
        D_{jj} &= \sum_{i=-\infty}^{q_j-1} (w_j b^i - \gamma \, w_j b^{i-1}) + p_j - \gamma w_j b^{q_j-1} = w_j \,\biggl( s_j + b^{q_j} \frac{1-\gamma}{b-1} \biggr) \\
        &\leq w_j \,\biggl( s_j + b^{\lfloor \log_b (s_j) \rfloor + 1} \frac{2 (1-\gamma)}{b-1} \biggr)
        .
    \end{align*}
    This implies $\Delta_{jj} = w_j D_{jj} \leq w^2_j F(s_j, s_j)$.

    Let $j \neq k \in [n]$ such that $s_j \leq s_k$ and let $q_k \coloneqq \lceil \log_b (s_k) \rceil$. First, we assume that $j$ and $k$ finish in the same round, i.e., $q_j = q_k$. If $j$ is executed before $k$ in every round, then
    \begin{align*}
    D_{kj}  &= \sum_{i=-\infty}^{q_j-1} \bigl(w_k b^i - \gamma \, w_k b^{i-1}\bigr) = w_k b^{q_j-1} \frac{b-\gamma}{b-1} = w_k b^{q_j - 1} \biggl( \frac{b - b\gamma}{b-1} + \frac{b\gamma - \gamma}{b-1} \biggr) \\
    &= w_k b^{q_j} \biggl( \frac{1 - \gamma}{b - 1} + \frac{\gamma}{b} \biggr).
    \intertext{Similarly, we obtain}
    D_{jk} &= \sum_{i=-\infty}^{q_j-1} \bigl(w_j b^i - \gamma \, w_j b^{i-1} \bigr) + p_j - \gamma\, w_j b^{q_j-1} 
    = w_j \Bigl( b^{q_j} \frac{1 - \gamma}{b - 1} + b^{q_j}  \frac{\gamma}{b} + s_j -  b^{q_j} \frac{\gamma}{b}  \Bigr) \\
    &= w_j  \Bigl( b^{q_j} \frac{1 - \gamma}{b - 1}  + s_j \Bigr).
    \end{align*}
    Overall, we obtain
    $\Delta_{jk} = w_k D_{jk} + w_j D_{kj} \leq w_j w_k \bigl( b^{q_j} \bigl( \frac{2 (1-\gamma)}{b-1} + \frac{\gamma}{b} \bigr) + s_k \bigr)$,
    where we used $s_j \leq s_k$ in the last step.
    If, on the other hand, $k$ is executed before $j$ in every round, with the same computation but $k$ and $j$ swapped, we obtain the same bound since $q_j = q_k$. If additionally $\lfloor \log_b (s_j) \rfloor = \lfloor \log_b (s_k) \rfloor$, then we also immediately get $\Delta_{jk} \leq w_j w_k F(s_j, s_k)$. Otherwise, 
    \[
        \Delta_{jk} \leq w_j w_k \biggl( b^{q_j} \biggl( \frac{2 (1-\gamma)}{b-1} + \frac{\gamma}{b} \biggr) + s_k \biggr) = w_j w_k \, \lim_{t' \nnearrow s_k} F(s_j, t') \leq w_j w_k F(s_j, s_k)
        ,
    \]
    where we used the monotonicity of $F$ in the second step.

    Second, we assume that $k$ finishes in a later round than job~$j$, i.e., $q_j < q_k$. In this case, we obtain 
    \begin{align*}
    D_{kj}  &\leq \sum_{i=-\infty}^{q_j} \bigl(w_k b^i - \gamma \, w_k b^{i-1}\bigr) = w_k b^{q_j + 1} \biggl( \frac{1 - \gamma}{b - 1} + \frac{\gamma}{b} \biggr),
    \intertext{where the inequality is tight, if $k$ is processed before $j$ in every round. We further obtain}
    D_{jk} &= \sum_{i=-\infty}^{q_j-1} \bigl(w_j b^i - \gamma \, w_j b^{i-1}\bigr) + p_j - \gamma\, w_j b^{q_j-1} 
    = w_j  \biggl( b^{q_j} \frac{1 - \gamma}{b - 1}  + s_j \biggr).
    \end{align*}
    This yields
    \begin{align*}
        \Delta_{jk} = w_k D_{jk} + w_j D_{kj} 
        &\leq w_j w_k \biggl( b^{q_j} \biggl( \frac{b - b\gamma + 1 - \gamma}{b-1} + \gamma \biggr) + s_j \biggr)
        \\
        &= w_j w_k \biggl( b^{q_j} \biggl( \frac{2 (1 - \gamma)}{b-1} + 1 \biggr) + s_j \biggr)
    \end{align*}
    If, additionally, $\lfloor \log_b (s_j) \rfloor < \lfloor \log_b (s_k) \rfloor$, then $\Delta_{jk} \leq w_j w_k F(s_j, s_k)$ follows immediately. Otherwise, if $\lfloor \log_b (s_j) \rfloor = \lfloor \log_b (s_k) \rfloor$ (and $\lceil \log_b(s_j) \rceil = q_j < q_k = \lceil \log_b (s_k)\rceil$), then $s_j = b^{q_j}$. Therefore,
    \begin{align*}
        \Delta_{jk} \leq w_j w_k \biggl( b^{q_j} \biggl( \frac{2 (1 - \gamma)}{b-1} + 1 \biggr) + s_j \biggr) = w_j w_k \lim_{t \nnearrow s_j} F(t, s_k) \leq w_j w_k F(s_j, s_k),
    \end{align*}
    where we again used the monotonicity of $F$.

    Overall, by \eqref{eq:det elq sum wmd}, we obtain 
    \[
    \norm{ \vec C^{\alg} (\vec{p}, \vec{w})}_{\vec w} = \sum_{1\leq j \leq k \leq n} \Delta_{jk} \leq \sum_{1\leq j \leq k \leq n} w_j w_k F(s_j, s_k) = U(\vec{p}, \vec{w}).
    \]

    For the second statement, we can use the same technique as in Lemma~4 in Jäger et al.~\cite{JSSgWW25} for the case of $\gamma = 0$. The over-estimator function~$F$ is piecewise linear and, as established above, non-decreasing with upward jumps, whenever the Smith ratio of a job is an integer power of~$b$. Therefore, for every job~$j$ for which the Smith ratio is not an integer power of~$b$, the function~$F$ (and, thus, the function~$U$ as well) is linear on a small interval containing~$s_j$. Hence, locally at~$s_j$ the function~$U$ is the quotient of two functions that are linear in~$s_j$ and, hence, the function~$U$ is also monotone in a small interval containing~$s_j$. Therefore, $s_j$ can either be rounded down to the next integer power of~$b$ or the next smaller Smith ratio of another job (whichever is closer), or rounded up to the next integer power of~$b$ or the next larger Smith ratio of another job (whichever is closer). Due to the monotonicity either rounding up or rounding down must increase the objective value. Iterating this process until all Smith ratios are integer powers of~$b$ completes the proof.
\end{proof}

\hypertarget{proof:lem:deterministic:quadratic-forms}{}
\deterministicquadraticforms*

\begin{proof}
    Let $(\vec{p}', \vec{w})$ be the instance obtained from Lemma~\ref{lem:overestimator} where every Smith ratio is a non-negative integer power of~$b$. Let $L \in \N_0$ be the integer that satisfies $s_n = b^L$. For $\ell \in \{0, \dotsc, L\}$, we define $J_\ell \coloneqq \{j \in [n] \mid s_j = b^\ell\}$ as the set of jobs with Smith ratio $b^\ell$. Let $x_\ell \coloneqq \sum_{j \in J_\ell} w_j$ and $y_{\ell} \coloneqq \sum_{j \in J_\ell} w_j^2$ for all $\ell = 0, \dotsc, L$.
    Assuming that jobs are ordered non-decreasingly by their Smith ratio, the optimal value for the instance $(\vec{p}', \vec{w})$ can be expressed as
    \begin{align}
        \norm{\vec{C}^{\opt} (\vec p', \vec w)}_{\vec w} &= \sum_{j=1}^n w_j \sum_{k=1}^n D^{\opt}_{kj} =
        \sum_{j=1}^n w_j \sum_{k=1}^j p'_k = \sum_{k=1}^n p'_k \sum_{j=k}^n w_j
        = \sum_{\ell = 0}^L \sum_{k \in J_{\ell}} p'_k \sum_{j=k}^n w_j \notag
        \\
        &= \sum_{\ell = 0}^L b^{\ell} \sum_{k \in J_{\ell}} w_k \sum_{j=k}^n w_j =  \sum_{\ell = 0}^L b^{\ell} \biggl( \sum_{\substack{k, j \in J_{\ell}: \\ k \leq j}} w_k w_j + \sum_{m = \ell + 1}^L \sum_{k \in J_\ell} w_k \sum_{j \in J_m} w_j \biggr) \notag \\
        &= \sum_{\ell = 0}^L b^{\ell} \biggl( \frac{1}{2} y_{\ell} + \frac{1}{2} x_{\ell}^2 + \sum_{m = \ell + 1}^L x_m x_{\ell} \biggr)
        = \sum_{\ell=0}^L \frac{1}{2} b^\ell y_\ell + \vec{x}^\top \vec{B}_L \vec{x}.
        \label{eq:deterministic:opt-matrix-form}
    \end{align}
    Note that the final representation of the optimal value in \eqref{eq:deterministic:opt-matrix-form} does not depend on the order of the jobs.
    
    Since the over-estimator function~$F$ satisfies $F(b^{\ell}, b^m) = b^\ell F(1,b^{m-\ell}) = b^{\ell} F(1, b^{\min(m-\ell, 1)})$ for all $\ell \leq m$, we obtain
    \begin{align}
        U(\vec{p}', \vec{w}) &= \sum_{\ell = 0}^L \sum_{j \in J_{\ell}} \biggl( \sum_{\substack{k \in J_{\ell}:\\k \ge j}} w_j w_k F(b^{\ell}, b^{\ell}) + \sum_{m=\ell+1}^L \sum_{k \in J_m} w_j w_k F(b^{\ell}, b^m) \biggr) \notag \\
        &= \sum_{\ell = 0}^L \biggl( b^{\ell} F(1,1) \sum_{\substack{j, k \in J_{\ell}:\\j \leq k}} w_j w_k + b^{\ell} F(1, b) \sum_{m=\ell+1}^L \sum_{j \in J_{\ell}} w_j \sum_{k \in J_m} w_k \biggr) \notag \\
        &= \sum_{\ell = 0}^L b^\ell \biggl(F(1,1) \Bigl( \frac{1}{2} y_{\ell} + \frac{1}{2} x_{\ell}^2 \Bigr) + F(1, b) \sum_{m=\ell+1}^L x_m x_{\ell} \biggr) \notag \\
        &= F(1,1) \norm{\vec{C}^{\opt} (\vec p', \vec w)}_{\vec w} + \bigl(F(1,b) - F(1,1)\bigr) \vec{x}^\top \vec{A}_L \vec{x}. \label{eq:deterministic:u-matrix-form}
    \end{align}
    With $F(1, 1) = \bigl( \frac{2(1-\gamma)}{b-1} + \frac{\gamma}{b} \bigr) b + 1$ and $F(1, b) = \bigl( \frac{2(1-\gamma)}{b-1} + 1 \bigr) b + 1$, we obtain $F(1,b) - F(1,1) = b - \gamma$ and thus
    \begin{equation*}
        \frac{U(\vec{p}', \vec{w})}{\wnorm{\vec{C}^{\opt} (\vec p', \vec w)}} \leq \biggl( \frac{2(1-\gamma)}{b-1} + \frac{\gamma}{b} \biggr) b + 1 + (b-\gamma) \cdot \frac{\vec{x}^\top \vec{A}_L \vec{x}}{\vec{x}^\top \vec{B}_L \vec{x}}. 
    \end{equation*}
    Therefore, the statement follows from \cref{lem:overestimator}.
\end{proof}

\pgfmathdeclarefunction{rhodetb}{2}{%
 \pgfmathparse{1+2*#1^(3/2)/(#1-1)+#2*(1-2*sqrt(#1)-#1)/(#1-1)}%
}

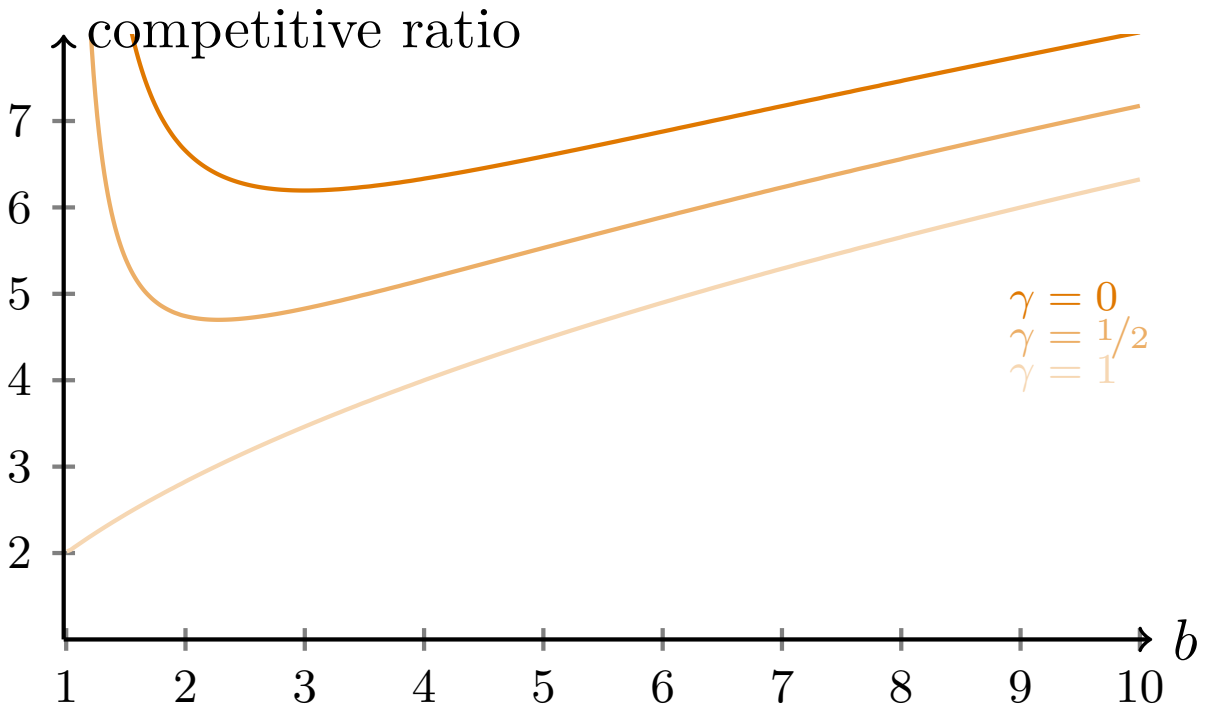
\begin{figure}[ht]
 \centering
 \begin{tikzpicture}
   \begin{axis}[
    width=7.2cm,
    height=4cm,
    scale only axis,
    xmin=0.979,
    xmax=10.104,
    ymin=1,
    ymax=8,
    axis x line=bottom,
    axis y line=middle,
    axis line style={thick,->},
    tick style={thick},
    xtick={1,...,10},
    ytick={2,3,4,5,6,7},
    tick label style={font=\footnotesize},
    clip=true,
    clip mode=individual
   ]
    \addplot[color4, thick, smooth, domain=1.005:10, samples=301]
      {rhodetb(x,0)};

    \addplot[color4!60, thick, smooth, domain=1.005:10, samples=301]
      {rhodetb(x,0.5)};
    
    \addplot[color4!30, thick, smooth, domain=1.005:10, samples=301]
      {rhodetb(x,1)};
    
    \node[anchor=west]  at (axis cs:10.104,1) {$b$};
    \node[anchor=west] at (axis cs:1,8) {competitive ratio};

    \node[anchor=west, font=\scriptsize, color=color4]
      at (rel axis cs:0.85,0.56) {$\gamma=0$};
    \node[anchor=west, font=\scriptsize, color=color4!60]
      at (rel axis cs:0.85,0.50) {$\gamma=\nicefrac12$};
    \node[anchor=west, font=\scriptsize, color=color4!30]
      at (rel axis cs:0.85,0.44) {$\gamma=1$};
   \end{axis}
  \end{tikzpicture}
  \caption{Competitive ratio of the deterministic $b$-scaling strategy for total weighted completion time as a function of~$b$.}\label{fig:detratioofb}
\end{figure}

\deterministictightness*

\begin{proof}
 In this proof, we write $\norm{\cdot} \coloneqq \wnorm[\vec 1]{\cdot} = \norm{\cdot}_1$ for the unweighted 1-norm.
    For any $L \geq 1$, let $\vec{z}_L = (z^{(L)}_\ell)_{0 \leq \ell \leq L}$ with $z^{(L)}_\ell \coloneqq \sqrt{\frac{2}{L+1}} \sin \bigl( \frac{\ell \pi}{L + 1} \bigr)$ and $\vec{x}_L \coloneqq \vec{Y}^{-1}_L \vec{z}_L$. As shown in the proof of Theorem~7 in \cite{JSSgWW25}, we have
    \[
        \lim_{L \to \infty} \frac{\vec{x}_L^\top \vec{A}_L \vec{x}_L}{\vec{x}_L^\top \vec{B}_L \vec{x}_L} = \frac{2 (\sqrt b - 1)}{b-1},
    \]
    i.e., the ratio of the quadratic forms in the upper bound of \cref{lem:deterministic:quadratic-forms} approaches the maximum possible value.
    We can now use the vector~$\vec{x}_L$ in order to construct actual instances $\vec{p}_L$ that also induce this maximum competitive ratio as follows. From Lemmas 24 and~26 in \cite{JSSgWW25}, we get that there exists some $\ell^*$ such that $x^{(L)}_\ell \geq 0$ for all $\ell^* \leq \ell \leq L$. 
    Therefore, for every $L \geq \ell^*$, the vector $\vec{n}_L = (n^{(L)}_\ell)_{0 \leq \ell \leq L}$ with
    \[
        n^{(L)}_\ell \coloneqq \begin{cases}
            0 & \text{if } \ell < \ell^*,\\
            \lfloor b^{L} x^{(L)}_\ell \rfloor & \text{if } \ell^* \leq \ell \leq L
        \end{cases}
    \]
    is a vector of non-negative integers. For any fixed $0 < \varepsilon < b - 1$, we can now construct the instance $\vec{p}_L (\varepsilon)$ by including $\smash{n^{(L)}_\ell}$ jobs with processing time $b^\ell + \varepsilon \in (b^{\ell}, b^{\ell + 1})$ for every $\ell \in \{0, \dotsc, L\}$. We let $\smash{n^{(L)} \coloneqq \sum_{\ell=0}^{L} n^{(L)}_\ell}$ be the total number of jobs in the instance.
    The optimal value for the instance $\vec{p}_L(\varepsilon)$ can be expressed as
    \[
        \norm{\vec{C}^\opt (\vec{p}_L(\varepsilon))} = \norm{\vec{C}^\opt (\vec{p}_L (0))} + \varepsilon \sum_{j=1}^{n^{(L)}} (n^{(L)} - j + 1) = \norm{\vec{C}^\opt (\vec{p}_L (0))} + \frac{n^{(L)}(n^{(L)}+1)}{2} \varepsilon 
        .
    \]
    Since $w_j = 1$ for every job, we have $q_j = \lceil \log_b (p_j) \rceil$ for all $j \in [n^{(L)}]$. In particular, we have $q_j = \ell + 1$ for all $\smash{n_{\ell}^{(L)}}$ jobs~$j$ with processing time $b^\ell + \varepsilon$. 
    To find the objective value for the $b$-scaling algorithm, similar to the proof of \proofref{lem:overestimator}, we compute the mutual delay of jobs~$j, k$ with $p_j \le p_k$, distinguishing the cases $j = k$, $j \neq k$ but $q_j = q_k$, and $q_j < q_k$. In particular, for the third case ($j \neq k$ and $q_j < q_k$), we assume that jobs from later rounds are always processed before jobs from earlier rounds. This can be achieved by ordering the jobs in the instance accordingly. We obtain
    \begin{align*}
        \Delta_{jj} &=  b^{q_j} \frac{(1- \gamma)}{b-1} +  b^{q_j - 1} + \varepsilon
        &&\text{if } j = k,
        \\
        \Delta_{jk} 
        &= b^{q_j} \Bigl(\frac{2(1-\gamma)}{b-1} + \frac{\gamma}{b} \Bigr) + b^{q_j-1} + \varepsilon
        &&\text{if } j \neq k , q_j = q_k,
        \\
        \Delta_{jk} 
        &= b^{q_j} \Bigl( \frac{2 (1-\gamma)}{b-1} + 1 \Bigr) + b^{q_j - 1}  + \varepsilon
        &&\text{if } j \neq k , q_j < q_k.
    \end{align*}
    Using the definition of the over-estimator function~$F$ in \eqref{eq:overestimator}, we obtain
    \[
        \Delta_{jk} = 
        \begin{cases}
            F(p^{(L)}_j(0), p^{(L)}_k(0)) + \varepsilon - \bigl( \frac{b(1-\gamma)}{b-1} + \gamma \bigr) p^{(L)}_j (0) & \text{if } j = k,\\
            F(p^{(L)}_j(0), p^{(L)}_k(0)) + \varepsilon & \text{if } j \neq k, q_j \leq q_k.
        \end{cases}
    \]
    Summing over all pairs of jobs, we obtain
    \[
        \norm{\vec C^{\alg} (\vec{p}_L (\varepsilon), \vec 1)} = U(\vec{p}_L(0), \vec 1) + \varepsilon \frac{n^{(L)} (n^{(L)} + 1)}{2} - \Bigl( \frac{b(1-\gamma)}{b-1} + \gamma \Bigr) \sum_{j=1}^{n^{(L)}} p^{(L)}_j (0).
    \]
    Since the processing times $\vec p_L(0)$ are integer powers of $b$, with \cref{eq:deterministic:opt-matrix-form,eq:deterministic:u-matrix-form}, we obtain
    \begin{align*}
        \lim_{\varepsilon \searrow 0} & 
        \frac{\norm{\vec C^{\alg} (\vec{p}_L (\varepsilon), \vec 1)}}{\norm*{\vec C^{\opt} (\vec{p}_L (\varepsilon), \vec 1)}} 
        =
        \frac{U(\vec{p}_L (0), \vec 1) - \bigl( \frac{b(1-\gamma)}{b-1} + \gamma \bigr) \sum_{j=1}^{n^{(L)}} p^{(L)}_j (0)}{\norm*{\vec C^{\opt} (\vec{p}_L (0), \vec 1)}} \\
        &=
        \biggl( \frac{2(1-\gamma)}{b-1} + \frac{\gamma}{b} \biggr) b + 1 + 
        \frac{(b - \gamma) \vec{n}_L^{\top} \vec{A}_L \vec{n}_L - \bigl( \frac{b(1-\gamma)}{b-1} + \gamma \bigr) \sum_{\ell=0}^{L} n^{(L)}_\ell b^\ell}{\sum_{\ell=0}^{L} \frac{1}{2} n^{(L)}_\ell b^\ell + \vec{n}_L^\top \vec{B}_L \vec{n}_L}
        \\
        &= \biggl( \frac{2(1-\gamma)}{b-1} + \frac{\gamma}{b} \biggr) b + 1 + 
        \frac{(b - \gamma) b^{-2L} \vec{n}_L^{\top} \vec{A}_L \vec{n}_L - \bigl( \frac{b(1-\gamma)}{b-1} + \gamma \bigr) b^{-2L} \sum_{\ell=0}^{L} n^{(L)}_\ell b^\ell}{\frac{1}{2} b^{-2L} \sum_{\ell=0}^{L} n^{(L)}_\ell b^\ell + b^{-2L} \vec{n}_L^\top \vec{B}_L \vec{n}_L}
        .
    \end{align*}
    As shown in the proof of Theorem~7 in \cite{JSSgWW25}, it holds that
    \begin{align*}
        \lim_{L \to \infty} b^{-2L} \sum_{\ell=0}^{L} n^{(L)}_\ell b^\ell &= 0, 
        \\
        \lim_{L \to \infty} b^{-2L} \vec{n}_L^\top \vec{A}_L \vec{n}_L - \vec{x}_L^\top \vec{A}_L \vec{x}_L &= 0,
        \\
        \lim_{L \to \infty} b^{-2L} \vec{n}_L^\top \vec{B}_L \vec{n}_L - \vec{x}_L^\top \vec{B}_L \vec{x}_L &= 0.
    \end{align*}
    Altogether, we obtain
    \begin{multline*}
        \lim_{L \to \infty} \lim_{\varepsilon \searrow 0} 
        \frac{\norm{\vec C^{\alg} (\vec{p}_L (\varepsilon))}}{\norm*{\vec C^{\opt} (\vec{p}_L (\varepsilon))}} 
        =
        \biggl( \frac{2(1-\gamma)}{b-1} + \frac{\gamma}{b} \biggr) b + 1 + 
        (b - \gamma) \lim_{L \to \infty} \frac{\vec{x}_L^{\top} \vec{A}_L \vec{x}_L}{\vec{x}_L^{\top} \vec{B}_L \vec{x}_L} 
        \\
        = \biggl( \frac{2(1-\gamma)}{b-1} + \frac{\gamma}{b} \biggr) b + 1 +  (b-\gamma) \cdot \frac{2 (\sqrt b - 1)}{b-1} 
        = 1 + \frac{2b^{3/2}}{b-1} + \gamma \frac{1 - 2 \sqrt{b} - b}{b - 1},
    \end{multline*}
    proving that the competitive ratio of the $b$-scaling algorithm converges to the upper bound given in \cref{thm:deterministic:b-scaling} for the family of instances $(\vec{p}_L(\varepsilon),\vec 1)_{L \in \N, \varepsilon > 0}$.
\end{proof}

\section{Omitted proofs from \texorpdfstring{\cref{sec:random}}{Section 6}}\label{apx:proofs:random}

\randoverestimator*

\begin{proof}
    Let us begin by showing that $f$ is positive and non-decreasing over its domain.
    We compute the first and second derivative with respect to $\alpha$ as
    \begin{align*}
        f^\prime(\alpha) = \frac{1}{2}+ \frac{1}{2 \alpha \ln b} - \frac{\gamma}{2 b \ln b } - \frac{\ln \alpha }{2 \ln b}
        \quad\text{and}\quad
        f^{\prime\prime}(\alpha) = - \frac{1 + \alpha}{2 \alpha^2 \ln b}
    \end{align*}
    respectively. 
    It is easy to see that $f^{\prime\prime}(\alpha) < 0$ for all $\alpha \in [1, b]$. 
    Thus $\alpha \mapsto f^\prime(\alpha)$ is decreasing over $[1, b]$.
    Hence, for all $\alpha \in [1, b]$, we have $f^\prime(\alpha) \geq f^\prime (b) = \frac{1}{2}+ \frac{1}{2 b \ln b} - \frac{\gamma}{2 b \ln b } - \frac{\ln b }{2 \ln b} \geq 0$, since $b > 1$ and $\gamma \in [0,1]$, which shows that $f$ is non-decreasing. 
    Therefore, it holds that $f(\alpha) \geq f(1) = \frac{1 + 1}{2} + \frac{2 - \gamma / b - \gamma}{\ln b} + \frac{1 - 1}{2 \ln b} (1 - \gamma/b - \ln 1) > 0$.
    Thus, $f$ is positive.
    
    Let $j,k \in [n]$ with $s_j \leq s_k$ be fixed, and set $\ell \in \mathbb{Z}$ and $u \in (0, 1]$ such that $s_j = b^{\ell + u}$.
    Moreover, let $q_j(\Xi) = \left\lceil \log_b s_j - \Xi \right\rceil = \ell + \chi_{\{\Xi < u\}}$, where $\chi_A$ is the indicator function of the event $A$.
    Thus, job $j$ completes in round $q_j(\Xi)$, in which job~$j$ is processed until completion or progress of $w_j b^{q_j(\Xi) + \Xi}$ is reached.
    Let us compute the mutual delay for the following cases:

    \noindent
    \emph{Case 1 ($j = k$).} 
    For any job $j$, we get
    \begin{align*}
        D_{jj} 
        &= \sum_{i=-\infty}^{q_j(\Xi)-1} (w_j b^{i + \Xi} - \gamma \, w_j b^{i+\Xi-1}) + p_j - \gamma w_j b^{q_j(\Xi) + \Xi -1} \\
        &= w_j \, \left(b^{q_j(\Xi) + \Xi} \,\frac{1 - \gamma}{b-1} + s_j\right).
    \end{align*}
    The expected value of the delay can thus be computed as
    \begin{align*}
        \mathbb{E} [\Delta_{jj}]
        &= w_j^2 \, \left(s_j + \frac{1 - \gamma}{b-1} b^{\ell} \, \int_0^1 b^{\xi + \chi_ {\{\xi < u\}}} \,\mathrm{d}\xi \, \right)\\
        &= w_j^2 \, \left(s_j + \frac{1 - \gamma}{b-1} b^{\ell} \, \left(\int_0^u b^{\xi +1} \,\mathrm{d}\xi + \int_u^1 b^{\xi} \,\mathrm{d}\xi\right) \, \right)\\
        &= w_j^2 \, \left(s_j + \frac{1 - \gamma}{\ln b \,(b-1)} b^{\ell} \,  \bigl(b (b^u - 1) + b - b^u\bigr)\, \right)\\
        &= w_j^2 \, \left(s_j + \frac{1 - \gamma}{\ln b} b^{\ell + u} \right)
        = w_j^2 s_j \, \left(1 + \frac{1 - \gamma}{\ln b} \right)
        \leq w_j^2 s_j f(1).
    \end{align*}

    \noindent
    \emph{Case 2 ($j \neq k$).}
    Let us fix a realization $\xi$ of $\Xi$ and compute $\mathbb{E}[\Delta_{jk} \mid \Xi = \xi]$.
    Again, we distinguish two cases:

    \noindent
    \emph{Case 2.1 ($q_j(\xi) = q_k(\xi)$).}
    If $q_j(\xi) = q_k(\xi)$, i.e., jobs $j$ and $k$ finish in the same round, we get
    \begin{align*}
        \mathbb{E}[D_{jk} \mid \Xi = \xi]
        &= \sum_{i=-\infty}^{q_j(\xi)-1} \left(w_j b^{i + \xi} - \gamma \, w_j b^{i + \xi-1}\right) + \frac{1}{2} \,\left(p_j - \gamma w_j b^{q_j(\xi)+ \xi -1}\right)\\
        &=  w_j \, \frac{b^{q_j(\xi) + \xi}}{b-1} - \gamma  w_j \frac{b^{q_j(\xi) + \xi - 1}}{b-1} + \frac{1}{2} \,\left(p_j - \gamma w_j b^{q_j(\xi)+ \xi -1}\right)\\
        &= w_j \, \left(b^{q_j(\xi) + \xi - 1}\,\left(\frac{b-\gamma}{b-1} - \frac{\gamma}{2}\right) + \frac{s_j}{2}\right)\\
        &= w_j \, \left(b^{q_j(\xi) + \xi - 1}\,\left(\frac{2 b-2 \gamma}{2(b-1)} - \frac{\gamma b - \gamma}{2(b-1)}\right) + \frac{s_j}{2}\right)\\
        &= w_j \, \left(b^{q_j(\xi) + \xi}\,\left(\frac{2 - \gamma/b - \gamma }{2(b-1)} \right) + \frac{s_j}{2}\right) \\
        &= w_j \, \left(b^{q_j(\xi) + \xi}\,\left(\frac{1 - \gamma}{b-1} + \frac{\gamma}{2b} \right) + \frac{s_j}{2}\right)
    \end{align*}
    and similarly
    \begin{align*}
        \mathbb{E}[D_{kj} \mid \Xi = \xi]
        = w_k \, \left(b^{q_k(\xi) + \xi}\,\left(\frac{1 - \gamma }{b-1} + \frac{\gamma}{2b} \right) + \frac{s_k}{2}\right),
    \end{align*} 
    where the factor $1/2$ appears since each pair has either relative order with probability $1/2$. 
    We thus obtain
    \begin{align*}
        \mathbb{E}[\Delta_{jk} \mid \Xi = \xi]
        &= w_k \mathbb{E}[D_{jk} \mid \Xi = \xi] + w_j \mathbb{E}[D_{kj} \mid \Xi = \xi]\\
        &= w_k \, \left(w_j \, \left(b^{q_j(\xi) + \xi}\,\left(\frac{1 - \gamma}{b-1} + \frac{\gamma}{2b} \right) + \frac{s_j}{2}\right)\right)\\
        &\quad+ w_j \, \left(w_k \, \left(b^{q_k(\xi) + \xi}\,\left(\frac{1 - \gamma}{b-1} + \frac{\gamma}{2b} \right) + \frac{s_k}{2}\right)\right)\\
        &= w_j w_k \, \left(b^{q_j(\xi) + \xi}\,\left(\frac{2 (1 - \gamma)}{b-1} + \frac \gamma b \right) + \frac{s_j + s_k}{2}\right),
    \end{align*}
    where we have used the fact that $q_j(\xi) = q_k(\xi)$.

    \noindent
    \emph{Case 2.2 ($q_j(\xi) < q_k(\xi)$).}
    If $q_j(\xi) < q_k(\xi)$, i.e., jobs $j$ and $k$ finish in different rounds, we get
    \begin{align*}
        \mathbb{E}[D_{jk} \mid \Xi = \xi]
        &= \sum_{i=-\infty}^{q_j(\xi)-1} \left(w_j b^{i + \xi} - \gamma \, w_j b^{i + \xi-1}\right) + p_j - \gamma w_j b^{q_j(\xi)+ \xi -1}\\
        &= w_j \, \left(b^{q_j(\xi) + \xi}\,\left(\frac{1-\gamma}{b-1} \right) + s_j\right)
    \end{align*}
    and 
    \begin{align*}
        \mathbb{E}[D_{kj} \mid \Xi = \xi]
        &= \sum_{i=-\infty}^{q_j(\xi)-1} \left(w_k b^{i + \xi} - \gamma \, w_k b^{i + \xi-1}\right) + \frac{1}{2} \left(w_k b^{q_j(\xi) + \xi}  - \gamma w_k b^{q_j(\xi)+ \xi -1}\right)\\
        &=  w_k \, \frac{b^{q_j(\xi) + \xi}}{b-1} - \gamma  w_k \frac{b^{q_j(\xi) + \xi - 1}}{b-1} + \frac{1}{2} \, \left(w_k b^{q_j(\xi) + \xi} - \gamma w_k b^{q_j(\xi)+ \xi -1}\right)\\
        &= w_k \, \left(b^{q_j(\xi) + \xi - 1}\,\left(\frac{b-\gamma}{b-1} - \frac{\gamma}{2}\right) + \frac{b^{q_j(\xi) + \xi}}{2}\right)\\
        &= w_k \, \left(b^{q_j(\xi) + \xi}\,\left(\frac{2 - \gamma/b - \gamma }{2(b-1)}\right) + \frac{b^{q_j(\xi) + \xi}}{2}\right) \\
        &= w_k \, b^{q_j(\xi) + \xi}\,\left(\frac{1 - \gamma}{b-1} + \frac{\gamma}{2b} + \frac{1}{2} \right).
    \end{align*}
    We thus obtain
    \begin{align*}
        &\mathbb{E}[\Delta_{jk} \mid \Xi = \xi] = w_k \mathbb{E}[D_{jk} \mid \Xi = \xi] + w_j \mathbb{E}[D_{kj} \mid \Xi = \xi]\\
        &= w_k \, \left(w_j \, \left(b^{q_j(\xi) + \xi}\,\left(\frac{1-\gamma}{b-1} \right) + s_j\right)\right) + w_j \, \left(w_k \, b^{q_j(\xi) + \xi}\,\left(\frac{1 - \gamma}{b-1} + \frac{\gamma}{2b} + \frac 1 2\right)\right)\\
        &= w_j w_k \left( b^{q_j(\xi) + \xi} \left( \frac{2(1-\gamma)}{b-1} + \frac{\gamma}{2b} + \frac 1 2 \right) + s_j \right)
    \end{align*}
    We will now compute the expected values starting with the case $s_k \geq b s_j$, as in this case $q_j(\xi) < q_k(\xi)$ for all $\xi \in (0,1)$.
    We get
    \begin{align*}
        \mathbb{E}[\Delta_{jk}] 
        &= w_j w_k \, \biggl(s_j + \biggl(\frac{2 (1-\gamma)}{b-1} + \frac{\gamma}{2b} + \frac{1}{2}\biggr) \, b^\ell\, \int_0^1 b^{\xi + \chi_{\{\xi < u\}}} \,\mathrm{d}\xi\biggr)\\
        &= w_j w_k \, \biggl(s_j + \biggl(\frac{2 (1-\gamma)}{b-1} + \frac{\gamma}{2b} + \frac{1}{2}\biggr) \, b^\ell\, \frac{b^u(b-1)}{\ln b}\biggr)\\
        &= w_j w_k s_j\, \biggl(1 + \frac{1}{\ln b}\biggl(2(1-\gamma) + \frac{\gamma}{2} - \frac{\gamma}{2b} + \frac{b-1}{2}\biggr) \biggr)\\
        &= w_j w_k s_j\, \biggl(1 + \frac{1}{\ln b}\biggl(2 - \frac{3\gamma}{2} - \frac{\gamma}{2b} + \frac{b-1}{2}\biggr) \biggr)\\
        &= w_j w_k s_j f(b)
        = w_j w_k s_j f(\min\{b, \nicefrac{s_k}{s_j}\})
    \end{align*}
    There remains the case that $s_j \leq s_k < b s_j$, in which it can occur that jobs $j$ and $k$ are completed in the same round.
    Let $\delta \in [0,1)$  such that $s_k = s_j \cdot b^\delta = b^{\ell + u + \delta}$.
    We distinguish the cases $u + \delta \leq 1$ and $u + \delta > 1$.
    Assume that $u + \delta \leq 1$.
    Then, it holds that $q_k(\xi) = \ell + \chi_{\{\xi < u + \delta\}}$, so that $(q_j(\xi), q_k(\xi)) = (\ell + 1, \ell + 1)$ if $\xi \in [0,u)$, $(q_j(\xi), q_k(\xi)) = (\ell, \ell + 1)$ if $\xi \in [u,u+\delta)$, and $(q_j(\xi), q_k(\xi)) = (\ell, \ell)$ if $\xi \in [u+\delta,1]$.
    Thus, we get
    \begin{align*}
        &\mathbb{E}[\Delta_{jk}] = w_j w_k \, \Bigg(\int_0^u b^{\ell + 1 + \xi}\,\left(\frac{2(1-\gamma)}{b-1} + \frac \gamma b\right) + \frac{s_j + s_k}{2} \mathrm{d} \xi \\
        &\hphantom{\mathbb{E}[\Delta_{jk}] = w_j w_k \,\Bigg(}{} + \int_u^{u+\delta} b^{\ell + \xi}\,\left(\frac{2(1-\gamma)}{b-1} + \frac{\gamma}{2b} + \frac 1 2\right) + s_j\,\mathrm{d}\xi\\
        &\hphantom{\mathbb{E}[\Delta_{jk} = w_j w_k \, \Bigg(}{} + \int_{u+\delta}^1 b^{\ell + \xi}\,\left(\frac{2(1 - \gamma)}{b-1} + \frac \gamma b \right) + \frac{s_j + s_k}{2} \mathrm{d} \xi\Bigg)\\
        &= w_j w_k \Bigg(\frac{s_j}{2}(1 + \delta) + \frac{s_k}{2} (1-\delta)+ \frac{b^\ell}{\ln b} \Bigg(\left(\frac{2(1 - \gamma)}{b-1} + \frac \gamma b\right) (b^{u+1} -b) \\
        &\quad+ \left(\frac{2(1-\gamma)}{b-1} + \frac{\gamma}{2b} + \frac{1}{2}\right) (b^{u + \delta} - b^u) + \left(\frac{2(1 - \gamma)}{b-1} + \frac \gamma b\right) (b-b^{u + \delta})\Bigg) \Bigg)\\
        &= w_j w_k s_j \left(\frac{1+\delta}{2} +  b^\delta\,\frac{1-\delta}{2} + \frac{1}{\ln b} \left(\left(\frac{2(1 - \gamma)}{b-1} + \frac \gamma b\right) (b-1) + (b^\delta - 1)\left(\frac 1 2 - \frac{\gamma}{2b}\right)\right) \right)\\
        &= w_j w_k s_j \left(\frac{1+\delta}{2} +  b^\delta\,\frac{1-\delta}{2} + \frac{1}{\ln b} \left(2 - \gamma - \frac \gamma b  + \frac{b^\delta - 1}{2}\left(1 - \frac \gamma b\right)\right) \right)\\
        &= w_j w_k s_j \biggl(\frac{1+b^\delta}{2} + \frac{\ln(b^\delta)}{2\ln b}(1-b^\delta) + \frac{2-\gamma/b - \gamma}{\ln b} + \frac{(b^\delta - 1)(1 - \gamma/b)}{2 \ln b}\biggr) \\
        &= w_j w_k s_j f(b^\delta)
        = w_j w_k s_j f(\nicefrac{s_k}{s_j})
        = w_j w_k s_j f(\min\{b, \nicefrac{s_k}{s_j}\}).\qedhere
    \end{align*}
    The second case can be dealt with similarly.
\end{proof}

\ratioofquadsrand*

\begin{proof}
    Without loss of generality, we rescale the instance so that $\min_{j \in [n]} s_j = 1$ and relabel jobs so that $s_1 \leq \ldots \leq s_n$.
    Choose $L$ a positive multiple of $K!$ large enough so that $s_j \leq \beta^L$ for all $j \in [n]$.
    For $\ell \in \{0, \ldots, L\}$, put
    \begin{align*}
        J_\ell \coloneqq \{j \in [n] \mid \beta^\ell \leq s_j < \beta^{\ell + 1}\}, 
        \quad
        x_\ell \coloneqq \sum_{j \in J_\ell} w_j,
        \quad 
        y_\ell \coloneqq \sum_{j \in J_\ell}w_j^2,
    \end{align*}
    so $[n] = J_0 \sqcup \ldots \sqcup J_L$.
    Since the optimum schedule processes jobs in WSPT order, we get
    \begin{align*}
        \norm*{\vec{C}^{\opt} (\vec{p}, \vec{w})}_{\vec{w}}
        = \sum_{j \in [n]} p_j \sum_{k = j}^n w_k
        \geq \sum_{\ell = 0}^L \beta^\ell \sum_{j \in J_\ell} w_j \bigg(\sum_{k \in J_\ell, k \geq j} w_k + \sum_{m = \ell + 1}^L \sum_{k \in J_m} w_k\bigg),
    \end{align*}
    where we used $p_j = w_j s_j \geq w_j \beta^\ell$ for $j \in J_\ell$.
    Expanding this expression and substituting $x_\ell $ and $y_\ell$ yields
    \begin{equation}\label{eq:proof:lemma:rand-lower-bound-opt}
        \norm*{\vec{C}^{\opt} (\vec{p}, \vec{w})}_{\vec{w}}
        \geq \sum_{\ell = 0}^L \beta^\ell \biggl(\frac{1}{2} y_\ell + \frac{1}{2} x_\ell^2 + \sum_{m = \ell + 1}^L x_\ell x_m\biggr)
        = \sum_{\ell = 0}^L \frac{1}{2}\beta^\ell y_\ell + \vec x^\top \vec B_L \vec x.
    \end{equation}
    By \Cref{eq:upper bound for randomized strat}, we have
    \begin{align*}
        \mathbb{E}\left[\norm*{\vec{C}^{\ralg}(\vec{p}, \vec{w})}_{\vec{w}}\right]
        \leq U(\vec p, \vec w) 
        = \sum_{1 \leq j \leq k \leq n} w_j w_k s_j \cdot f \biggl(\min \biggl\{b, \frac{s_k}{s_j}\biggr\}\biggr) 
    \end{align*}
    Now, group job pairs by buckets they fall in.
    For $j \in J_\ell$, $k \in J_m$, with $\ell \leq m$, there are three cases:
    If $j = k$, we get $w_j^2 s_j f(1) \leq w_j^2 \beta^{\ell + 1} f(\beta)$, using $s_j \leq \beta^{\ell + 1}$ and $f$ non-decreasing. 
    If $j \neq k$ and $\ell = m$, we have $1 \leq s_k / s_j < \beta$, so $f(\min(b, s_k/s_j)) \leq f(\beta)$, hence the contribution is $\leq w_j w_k \beta^{\ell + 1} f(\beta)$.
    If $m > \ell$, then $s_k / s_j < \beta^{m - \ell + 1}$, so $\min(b, s_k/s_j)  = \beta^{\min(K, m - \ell + 1)}$, hence the contribution is $\leq w_j w_k \beta^{\ell + 1} f(\beta^{\min(K, m - \ell + 1)})$.
    This yields
    \begin{align*}
        &\mathbb{E}\left[\norm*{\vec{C}^{\ralg}(\vec{p}, \vec{w})}_{\vec{w}}\right]\\
        &\leq \beta f(\beta) \sum_{\ell = 0}^L \beta^\ell \left(\frac{1}{2}y_\ell + \frac{1}{2} x_\ell^2\right) + \beta \sum_{\ell = 0}^L \sum_{m = \ell + 1}^L x_\ell x_m \beta^\ell f(\beta^{\min(K, m-\ell+1)})\\
        &= \beta \Biggl(f(\beta) \biggl(\sum_{\ell = 0}^L \frac{1}{2} \beta^\ell y_\ell + \vec x^\top \vec B_L \vec x\biggr) + \sum_{\ell = 0}^L\sum_{m = \ell + 1}^L x_\ell x_m \beta^\ell \left(f(\beta^{\min(K, m-\ell+1)}) - f(\beta)\right)\Biggr)\\
        &\leq \beta \left(f(\beta) \cdot \norm*{\vec{C}^{\opt} (\vec{p}, \vec{w})}_{\vec{w}} + \vec x^\top \vec A_L \vec x\right).
    \end{align*}
    Using linearity of the expected value, dividing by $\norm{\vec{C}^{\opt} (\vec{p}, \vec{w})}_{\vec{w}}$, using~\eqref{eq:proof:lemma:rand-lower-bound-opt}, and dropping $\frac{1}{2} \sum_\ell \beta^\ell y_\ell \geq 0$ in the denominator gives
    \begin{align*}
        \frac{\mathbb{E}\left[\norm*{\vec{C}^{\ralg}(\vec{p}, \vec{w})}_{\vec{w}}\right]}{\norm*{\vec{C}^{\opt} (\vec{p}, \vec{w})}_{\vec{w}}} 
        \leq \beta \biggl(f(\beta) + \frac{\vec x^\top \vec A_L \vec x}{\vec x^\top \vec B_L \vec x}\biggr),
    \end{align*}
    concluding the proof.
\end{proof}

\hypertarget{proof:thm:comp_ratio_rand}{}
\compratiorand*

\pgfmathdeclarefunction{rhorandb}{2}{%
 \pgfmathparse{(sqrt(#1)*(1-#2)+2*#1-1-#2)/(sqrt(#1)*ln(#1))}%
}

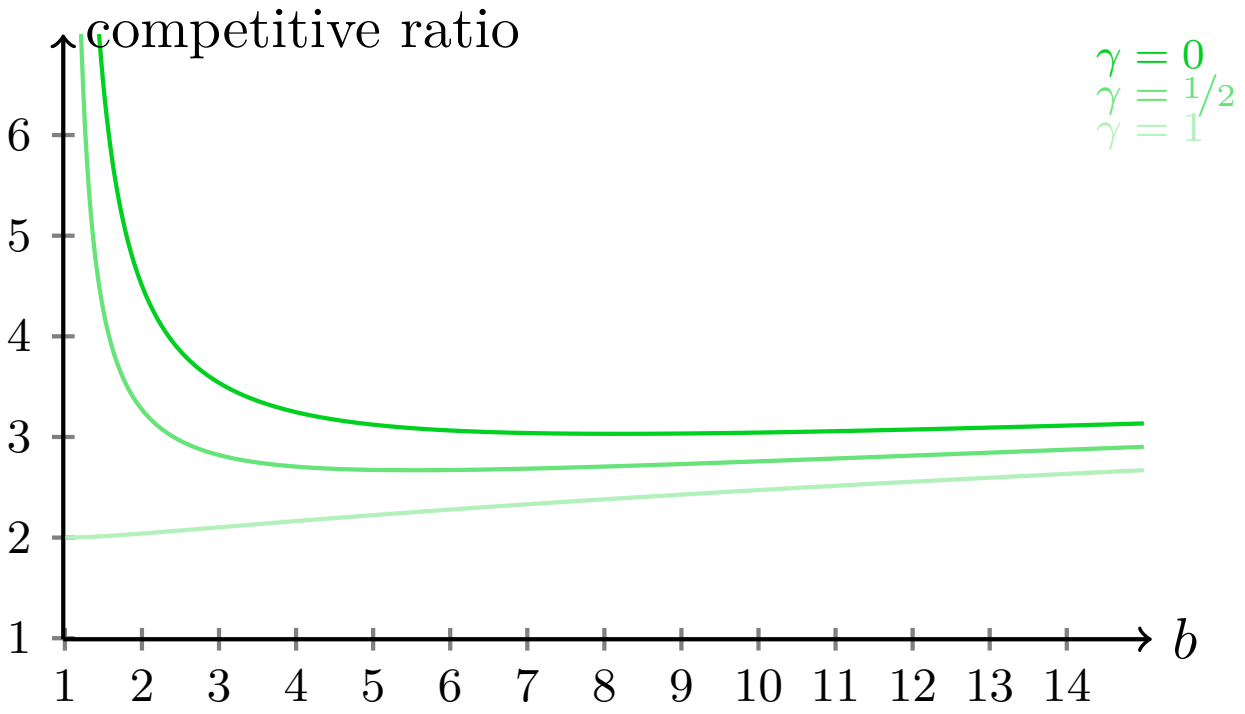
\begin{figure}[ht]
 \centering
 \begin{tikzpicture}
   \begin{axis}[
    width=7.2cm,
    height=4cm,
    scale only axis,
    xmin=0.979,
    xmax=15.104,
    ymin=.99,
    ymax=7,
    axis x line=bottom,
    axis y line=middle,
    axis line style={thick,->},
    tick style={thick},
    xtick={1,...,14},
    ytick={1,2,3,4,5,6},
    tick label style={font=\footnotesize},
    clip=true,
    clip mode=individual
   ]
    \addplot[color5, thick, smooth, domain=1.005:15, samples=301]
      {rhorandb(x,0)};

    \addplot[color5!60, thick, smooth, domain=1.005:15, samples=301]
      {rhorandb(x,0.5)};
    
    \addplot[color5!30, thick, smooth, domain=1.005:15, samples=301]
      {rhorandb(x,1)};
    
    \node[anchor=west]  at (axis cs:15.104,1) {$b$};
    \node[anchor=west] at (axis cs:1,7) {competitive ratio};

    \node[anchor=west, font=\scriptsize, color=color5]
      at (rel axis cs:0.93,0.96) {$\gamma=0$};
    \node[anchor=west, font=\scriptsize, color=color5!60]
      at (rel axis cs:0.93,0.90) {$\gamma=\nicefrac12$};
    \node[anchor=west, font=\scriptsize, color=color5!30]
      at (rel axis cs:0.93,0.84) {$\gamma=1$};
   \end{axis}
  \end{tikzpicture}
  \caption{Competitive ratio of the randomized $b$-scaling strategy for total weighted completion time as a function of $b$.}\label{fig:randratioofb}
\end{figure}

\begin{proof}
    By \cref{lem:ratio_of_quads_rand} we have for every $K \in \N_{>1}$ and corresponding $\beta = b^{\frac 1 K}$, $\vec A_L$, and $\vec B_L$ that
     \begin{equation} \label{ineq:upper_bound_rand}
      \frac{\mathbb{E}\bigl[\norm{\vec{C}^{\ralg} (\vec{p}, \vec{w})}_{\vec{w}}\bigr]}{\norm*{\vec{C}^{\opt} (\vec{p}, \vec{w})}_{\vec{w}}}
      \leq \beta \biggl(f(\beta) + \frac{\vec x^\top \vec A_L \vec x}{\vec x^\top \vec B_L \vec x}\biggr).
     \end{equation}
     For now let $K \in \N_{>1}$ be fixed. 
     By \cite[Lemma~25]{JSSgWW25}, the second summand is bounded by
     \begin{align*}
         \sup_{\vec x \in \R^{\{0,\dotsc,L\}}} \frac{\vec x^\top \vec A_L \vec x}{\vec x^\top \vec B_L \vec x} 
         = \lambda_{\max}(\vec Z_L),
         \quad\text{with}\quad
         \vec{Z}_L = \left(\begin{array}{c|c}
            0   & \vec{u}^\top\ \  \vec{0}^\top\\\hline
            \begin{matrix}\vec{u}\\\vec{0}\end{matrix} & \vec{T}_L
        \end{array}\right),
     \end{align*}
    where $\vec{u}\in\mathbb{R}^{K-1}$ has coordinates 
    $u_i=\frac{f(\beta^{i+1})-f(\beta^i)}{\sqrt{\beta^i-\beta^{i-1}}}$, $i=1,\ldots,K-1$, and $\vec{T}_L$ is the $L\times L$ banded symmetric Toeplitz matrix of bandwidth $2(K-1)+1$ with elements
    \begin{equation}\label{tk_f}
     t_k \coloneqq \left\{\begin{array}{ll}
                \frac{-2}{\beta-1} [f(\beta^2)-f(\beta)] & \text{ if }k=0,\\
                \frac{1}{\beta^{k/2}(\beta-1)} [(\beta+1)f(\beta^{k+1})-f(\beta^{k+2})-\beta f(\beta^k)] & \text{ if }1\leq k\leq K-2,\\
                \frac{1}{\beta^{(K-3)/2}(\beta-1)}[f(\beta^K)-f(\beta^{K-1})] & \text{ if }k= K-1.
                   \end{array}
    \right.
    \end{equation}
    on its $k$th and $-k$th superdiagonals.
    Substitution of
    \begin{align*}
        f(\beta^k) 
        &= \frac{1}{2}\left(1 + \frac{k}{K} + \left(1 - \frac{k}{K}\right)\,\beta^k+ \frac{3 -\gamma/b + \beta^k(1-\gamma/b)}{\ln b}\right) - \frac{\gamma}{\ln b},
    \end{align*}
    yields the expression
    \begin{equation}
        t_k 
        = \begin{cases}
        \frac{1+2\beta}{K} - \beta\bigl(1+\frac{1-\gamma/b}{\ln b}\bigr) &\text{if } k = 0,\\
        \frac{1+\beta^{k+1}}{2K\beta^{k/2}} &\text{if } 1 \le k \le K-2,\\
        \frac{1}{2\beta^{(K-1)/2}}\bigl(\frac{b-\gamma}{\ln b}- \frac{b-\beta}{K(\beta-1)}\bigr) &\text{if } k = K-1.
    \end{cases}\end{equation}

    In the proof of \cite[Theorem~10]{JSSgWW25}, the authors show for the special case~$\gamma = 0$ that $\lambda_{\max}(\vec Z_L) \le t_0 + 2 \sum_{k=1}^{K-1} t_k$. 
    Their proof only uses the representation of $u$ and $\vec T_L$ in terms of the function~$f$ and not the specific form of $f$. 
    Therefore, it transfers verbatim to our case. It is this step that requires $L$ to be a multiple of $K!$.
    Taking limits, we get $f(\beta) \xrightarrow{K \to \infty} f(1) = 1 + \frac{2-\gamma/b-\gamma}{\ln b}$, and $\sum_{k=1}^{K-2} t_k \xrightarrow{K \to \infty} \frac{b-1}{\sqrt b \ln b}$. 
    Moreover, we have $t_0 \xrightarrow{K \to \infty} -\bigl(1 + \frac{1-\gamma/b}{\ln b}\bigr)$ and $t_{K-1} \xrightarrow{K \to \infty} \frac{1}{2\sqrt b} \bigl(\frac{b-\gamma}{\ln b} - \frac{b-1}{\ln b}\bigr) = \frac{1-\gamma}{2 \sqrt b \ln b}$.
    We obtain the final bound by combining these limits:
    \begin{align*}
        \frac{\mathbb{E}\left[\norm{\vec{C}^{\ralg} (\vec{p}, \vec{w})}_{\vec{w}}\right]}{\norm*{\vec{C}^{\opt} (\vec{p}, \vec{w})}_{\vec{w}}}
        &\leq \lim_{K \rightarrow \infty} \beta \biggl(f(\beta) + t_0 + 2 \sum_{k = 1}^{K-1} t_k\biggr)\\
        &= 1 + \frac{2 - \gamma / b - \gamma}{\ln b} - \left(1 + \frac{1-\gamma/b}{\ln b}\right) + \frac{2(b-1)}{\sqrt{b} \ln b} + \frac{1-\gamma}{\sqrt{b} \ln b}\\
        &= \frac{2 - \gamma / b - \gamma}{\ln b} - \frac{1 - \gamma/b}{\ln b} + \frac{2(b-1)}{\sqrt{b} \ln b} + \frac{1-\gamma}{\sqrt{b} \ln b}\\
        &= \frac{\sqrt b (1-\gamma) + 2b - 1 - \gamma}{\sqrt{b}\ln b},
    \end{align*}
    concluding the proof. 
\end{proof}

\tightnessrand*

\begin{proof}
    Throughout the tightness proof, we drop the dependence on the weights, as they are always $1$. 
    Fix $K\in\N_{>0}$ and put $\beta=b^{1/K}$, so $\beta\in(1,b]$ and $\beta^{K}=b$.
    For $L\in\N$ let
    \begin{align}\label{eq:Adef}
        \vec A^\prime_L 
        \coloneqq \Big(\tfrac12\,a'_{|m-\ell|}\,\beta^{\min(\ell,m)}\Big)_{0\le\ell,m\le L},
        \qquad
        a^\prime_i 
        \coloneqq f\big(\beta^{\min(K,i)}\big) - f(1),
    \end{align}
    and let $\vec B_L = \vec Y_L^{\top} \vec Y_L$ be the Cholesky factorization of
    $\vec B_L=\big(\tfrac12\beta^{\min(\ell,m)}\big)_{0\le\ell,m\le L}$.
    By \cite[Lemma~25]{JSSgWW25} applied with $a_i = a'_i$,
    \begin{align}\label{eq:Z}
        \vec Y_L^{-\top} \vec A^\prime_L \vec Y_L^{-1}
        = \left(\begin{array}{c|c}
                0   & (\vec u^\prime)^\top \ \\\hline
                \begin{matrix}\vec u^\prime\\\end{matrix} & \vec{T}_L'
            \end{array}\right)
        \eqqcolon \vec Z^\prime_L,
        \quad
        \vec u^\prime 
        = (u'_1,\dots,u^\prime_K,0,\dots,0)^{\top}\in\R^{L},
    \end{align}
    where $\vec T^\prime_L$ is the $L\times L$ banded
    symmetric Toeplitz matrix of bandwidth $2K+1$ whose entry on the $k$th and $(-k)$th superdiagonals is
    \begin{align}\label{eq:tk}
        t^\prime_k
        = \begin{cases}
            \frac{1}{K}-\left(1+\frac{1-\gamma/b}{\ln b}\right), 
            & \text{if } k=0,\\
            \frac{1+\beta^{k}}{2K\beta^{k/2}}, 
            & \text{if } 1\le k\le K-1,\\
            \frac{1}{2\beta^{K/2}}\left(\frac{b-\gamma}{\ln b}-\frac{b-\beta}{K(\beta-1)}\right), 
            &\text{if } k=K.
        \end{cases}
    \end{align}
    Note that these only differ on the boundaries, i.e., for $k \in \{0, K\}$ from those in \cite[Theorem~11]{JSSgWW25}.
    Define $\vec z_L=(z^{(L)}_\ell)_{0\le\ell\le L}$ by
    $z^{(L)}_\ell\coloneqq\sqrt{\tfrac{2}{L+1}}\,\sin\!\big(\tfrac{\ell\pi}{L+1}\big)$ and set $\vec x_L \coloneqq \vec Y_L^{-1} \vec z_L \in \R^{\{0, \ldots, L\}}$. 
    Since $z^{(L)}_0=0$, expanding the block form \eqref{eq:Z} gives
    \begin{align}\label{eq:13}
        \vec x_L^{\top} \vec A^\prime_L \vec x_L
        = \vec z_L^{\top} \vec Z^\prime_L \vec z_L
        = \tilde{\vec z}_L^{\top} \vec T^\prime_L \tilde{\vec z}_L,
        \qquad \text{where } \tilde{\vec z}_L\coloneqq (z^{(L)}_1,\dots,z^{(L)}_L)^{\top} \in \R^L.
    \end{align}
    Moreover $\vec x_L^{\top} \vec B_L \vec x_L = \vec z_L^{\top} \vec Y_L^{-\top}(\vec Y_L^{\top} \vec Y_L)\vec Y_L^{-1} \vec z_L
    =\norm*{\vec z_L}_2^2=1$.
    By \cite[Lemmas~24, 26]{JSSgWW25} there is $\ell^\ast\in\N_{>0}$ such that
    $x^{(L)}_\ell\ge0$ for all $L\ge\ell\ge\ell^\ast$. 
    Thus, the vector defined by
    \begin{align*}
        (\vec n_L)_\ell \coloneqq \begin{cases}
            0 &\text{if } \ell < \ell^\ast,\\
            \lfloor \beta^L x_\ell^{(L)} \rfloor & \text{if } \ell \geq \ell^\ast,
        \end{cases}
    \end{align*}
    is a non-negative integer vector.
    This vector defines the instance $\vec p_L$ consisting of $n_\ell^{(L)}$ jobs with processing time $\beta^\ell$ for $\ell \in \{0, \ldots, L\}$.
    
    Let us compute the objective values of \opt{} and \ralg{} for this instance.
    Ordering jobs by non-decreasing processing time (SPT) yields
    \begin{align}\label{eq:opt}
        \norm*{\vec C^{\opt}(\vec p_L)}
        =\sum_{\ell=0}^{L}\beta^{\ell}\Big(\frac{n^{(L)}_\ell(n^{(L)}_\ell+1)}{2}
            +\sum_{m=\ell+1}^{L}n^{(L)}_\ell n^{(L)}_m\Big)
        =\sum_{\ell=0}^{L}\frac{n^{(L)}_\ell}{2}\beta^{\ell}+\vec n_L^{\top}\vec B_L\vec n_L.
    \end{align}
    Similarly to \proofref{lem:deterministic:quadratic-forms}, we obtain
    \begin{align}\label{eq:alg}
    \begin{split}
        &\norm*{\vec C^{\ralg}(\vec p_L)}\\
        &= \sum_{\ell = 0}^L \biggl(\frac{n_\ell^{(L)} (n_\ell^{(L)} + 1)}{2} \beta^\ell f(1) - \frac{(b - \gamma) n_\ell^{(L)} \beta^\ell }{b \ln b}\biggr)
            + \sum_{\ell = 0}^L \sum_{m > \ell} n_\ell^{(L)} n_m^{(L)} \beta^\ell f(\beta^{\min(m - \ell, K)})\\
        &= f(1) \cdot \sum_{\ell = 0}^L \beta^\ell\biggl(\frac{n_\ell^{(L)} (n_\ell^{(L)} + 1)}{2} + \sum_{m > \ell} n_\ell^{(L)} n_m^{(L)} \biggr) \\
            &\quad\quad- \sum_{\ell = 0}^L\frac{(b - \gamma) n_\ell^{(L)} \beta^\ell}{b \ln b} + \sum_{\ell = 0}^L \sum_{m > \ell} n_\ell^{(L)} n_m^{(L)} \beta^\ell (f(\beta^{\min(m - \ell, K)} ) - f(1)))\\
        &= f(1) \norm*{\vec C^{\opt}(\vec p_L)}
            - \frac{b - \gamma}{b} \sum_{\ell=0}^{L}\frac{n^{(L)}_\ell\beta^{\ell}}{\ln b}
            + \vec n_L^{\top}\vec A^\prime_L\vec n_L.
    \end{split}
    \end{align}
    
    Next, we will derive a lower bound on the ratio of \ralg{} and \opt{}.
    Combining \eqref{eq:opt} and \eqref{eq:alg} and multiplying numerator and
    denominator by $\beta^{-2L}$ yields
    \begin{align*}
        \frac{\norm*{\vec C^{\ralg}(\vec p_L)}}{\norm*{\vec C^{\opt}(\vec p_L)}}
        = f(1) 
        + \frac{\beta^{-2L}\vec n_L^{\top}\vec A^\prime_L\vec n_L
        - \frac{b - \gamma}{b} \sum_\ell \frac{n^{(L)}_\ell}{\ln b}\beta^{\ell-2L}}
        {\beta^{-2L}\vec n_L^{\top}\vec B_L\vec n_L
        + \sum_\ell \frac{n^{(L)}_\ell}{2} \beta^{\ell-2L}}.
    \end{align*}
    All the limits from the proof of \cite[Theorem~11]{JSSgWW25} carry over.
    Thus, the ratio converges similarly to a single quadratic form in the matrix $\vec T_L^\prime$
    \begin{align}\label{eq:ratiolim}
      \lim_{L \to \infty} \frac{\norm*{\vec C^{\ralg}(\vec p_L)}}{\norm*{\vec C^{\opt}(\vec p_L)}}
      = f(1) + \lim_{L \to \infty} \tilde{\vec z}_L^\top \vec T_L' \tilde{\vec z}_L \ge f(1) +  t'_0+2\sum_{k=1}^{K}t'_k.
    \end{align}
    
    Thus, we constructed a sequence $\vec p_L$ for every $K$ for which the competitive ratio converges to $f(1) + t'_0+2\sum_{k=1}^{K}t'_k$.
    Similar computations as in the proof of \proofref{thm:comp_ratio_rand} give
    \begin{align*}
        \lim_{K\to\infty} t'_0+2\sum_{k=1}^{K}t'_k
      =-\,1-\frac{1-\gamma/b}{\ln b}
        +\frac{2(b-1)}{\sqrt b\,\ln b}
        +\frac{1-\gamma}{\sqrt b\,\ln b}.
    \end{align*}
    We have $f(1)=1+\tfrac{2-\gamma-\gamma/b}{\ln b}$.
    Putting everything together, we get
    \begin{align*}
        f(1) - 1 - \frac{1-\gamma/b}{\ln b}
        + \frac{2(b-1)}{\sqrt b\,\ln b}
        + \frac{1 - \gamma}{\sqrt b\,\ln b}
        = \frac{\sqrt b (1 - \gamma) + 2b - 1 - \gamma}{\sqrt b \ln b}.
    \end{align*}
    By \cite[Lemma~28]{JSSgWW25} there exists a sequence of instances attaining this value, the matching upper bound giving the reverse inequality.
\end{proof}

\uniquesolution*

\begin{proof}
    By substituting $b = x^2$, we obtain \[0 = (2x^2+1+\gamma)\ln x - 2(x+1)\Bigl(x - \frac{1+\gamma}{2}\Bigr) \eqqcolon g(x).\]

    We compute the first three derivatives:
    \begin{align*}
        g'(x) 
        &= 4x\ln x + \frac{(1+\gamma-2x)(1+x)}{x}, \\
        g''(x) 
        &= 4\ln x - \frac{1+\gamma}{x^2} + 2, \\
        g'''(x) 
        &= \frac{4x^2 + 2(1+\gamma)}{x^3}.
    \end{align*}
    The third derivative is strictly positive for $x > 1$. Therefore, the second derivative is strictly increasing on $(1,\infty)$. Moreover, $g''(1) = 1 - \gamma$, so $g''(x) > 0$ for all $x > 1$. Therefore, the first derivative is strictly increasing on $(1,\infty)$, implying that it has at most one root in that interval, where its sign changes from negative to positive. This implies that $g$ has at most one critical point $x > 1$, which then must be a local minimum. Furthermore, $g(1) = -2(1-\gamma) < 0$ and $g(x) \xrightarrow{x \to \infty} \infty$. That means, when $g$ becomes increasing for the first time, it remains strictly increasing thereafter and will take the value zero exactly once.
\end{proof}

\end{document}

%% file: setup.tex
\usepackage[T1]{fontenc}
\usepackage[utf8]{inputenc}
\usepackage[UKenglish]{babel}
\usepackage[a4paper,margin=1in]{geometry}
\usepackage{lmodern}
\usepackage{microtype}

\usepackage{amsmath}
\usepackage{amssymb}
\usepackage{amsthm}
\usepackage{mathtools,dsfont,bm,nicefrac,stmaryrd}

\usepackage[dvipsnames]{xcolor}
\usepackage{tikz}
\usetikzlibrary{calc,decorations.pathreplacing,patterns,positioning}
\usepackage{pgfplots}
\usepgfplotslibrary{colormaps}
\pgfplotsset{compat=1.17}

\usepackage{subcaption}
\usepackage{algorithm}
\usepackage{algpseudocode}
\algrenewcommand\algorithmicrequire{\textbf{Input:}}
\algrenewcommand\algorithmicensure{\textbf{Output:}}

\usepackage{thm-restate}

\newtheorem{theorem}{Theorem}
\newtheorem{lemma}[theorem]{Lemma}

\theoremstyle{definition}

\theoremstyle{remark}

\usepackage[hidelinks]{hyperref}
\usepackage[capitalise,noabbrev]{cleveref}
\crefname{equation}{equation}{equations}
\usepackage{orcidlink}

\usepackage{xspace}

%% file: makros.tex
\newcommand{\E}{\mathbb{E}}
\newcommand{\R}{\mathbb{R}}
\newcommand{\N}{\mathbb{N}}
\newcommand{\Z}{\mathbb{Z}}

\renewcommand{\vec}[1]{\mathbf{#1}}

\newcommand{\mathsc}[1]{{\normalfont\textsc{#1}}}

\newcommand{\opt}{\ensuremath{\mathsc{Opt}}}
\newcommand{\alg}[1][b]{{\ensuremath{\mathsc{Alg}}}}

\newcommand{\spt}{\ensuremath{\mathrm{SPT}}}

\newcommand{\wspt}{\ensuremath{\mathrm{WSPT}}}
\newcommand{\rawspt}{\ensuremath{\mathrm{RA}\text{-}\mathrm{WSPT}}}

\newcommand{\wrr}{\ensuremath{\mathrm{WRR}}}
\newcommand{\ralg}{\ensuremath{\mathsc{RAlg}}}

\DeclarePairedDelimiter{\norm}{\lVert}{\rVert} 
\newcommand{\wnorm}[2][\vec w]{\left\lVert#2\right\rVert_{#1}} 
\DeclarePairedDelimiterXPP{\wknorm}[3]{}\lVert\rVert{_{#2,#1}}{#3}
\newcommand{\abs}[1]{\left\lvert#1\right\rvert} 

\newcommand{\threefield}[3]{%
\def\temp{#2}%
$#1 \, \vert 
\ifx\temp\empty{} \else \, #2 \, \fi
 \vert \, \sum #3$}

\renewcommand{\epsilon}{\varepsilon}

\newcommand{\proofref}[1]{\namecref{#1}~\hyperlink{proof:#1}{\ref*{#1}}}

\AtBeginDocument{
 \definecolor{color1}{rgb}{0.99,0.78,0.07}
 
 \definecolor{color2}{RGB}{208,0,31}
 \newcommand{\colortwoname}{red\xspace}
 \definecolor{color3}{RGB}{0,114,178}
 \newcommand{\colorthreename}{blue\xspace}
 \definecolor{color4}{RGB}{224,120,0}
 
 \definecolor{color5}{RGB}{0,208,31}
 
}

%% file: competitive-ratio-plot-data-gamma-0.tex
\draw[color=color5, thick]
(0.005,4.00738) -- 
(0.01,4.01488) -- 
(0.015,4.02248) -- 
(0.02,4.03019) -- 
(0.025,4.03801) -- 
(0.03,4.04593) -- 
(0.035,4.05397) -- 
(0.04,4.06211) -- 
(0.045,4.07035) -- 
(0.05,4.0787) -- 
(0.055,4.08716) -- 
(0.06,4.09572) -- 
(0.065,4.10439) -- 
(0.07,4.11315) -- 
(0.075,4.12202) -- 
(0.08,4.13099) -- 
(0.085,4.14005) -- 
(0.09,4.14921) -- 
(0.095,4.15845) -- 
(0.1,4.16778) -- 
(0.105,4.17719) -- 
(0.11,4.18667) -- 
(0.115,4.19622) -- 
(0.12,4.20583) -- 
(0.125,4.2155) -- 
(0.13,4.22522) -- 
(0.135,4.23499) -- 
(0.14,4.2448) -- 
(0.145,4.25464) -- 
(0.15,4.26451) -- 
(0.155,4.2744) -- 
(0.16,4.28432) -- 
(0.165,4.29424) -- 
(0.17,4.30418) -- 
(0.175,4.31412) -- 
(0.18,4.32407) -- 
(0.185,4.33401) -- 
(0.19,4.34395) -- 
(0.195,4.35387) -- 
(0.2,4.36378) -- 
(0.205,4.37368) -- 
(0.21,4.38356) -- 
(0.215,4.39341) -- 
(0.22,4.40325) -- 
(0.225,4.41305) -- 
(0.23,4.42283) -- 
(0.235,4.43258) -- 
(0.24,4.44229) -- 
(0.245,4.45197) -- 
(0.25,4.46162) -- 
(0.255,4.47123) -- 
(0.26,4.4808) -- 
(0.265,4.49033) -- 
(0.27,4.49982) -- 
(0.275,4.50926) -- 
(0.28,4.51867) -- 
(0.285,4.52803) -- 
(0.29,4.53734) -- 
(0.295,4.54662) -- 
(0.3,4.55584) -- 
(0.305,4.56502) -- 
(0.31,4.57415) -- 
(0.315,4.58324) -- 
(0.32,4.59227) -- 
(0.325,4.60126) -- 
(0.33,4.6102) -- 
(0.335,4.61909) -- 
(0.34,4.62794) -- 
(0.345,4.63673) -- 
(0.35,4.64547) -- 
(0.355,4.65417) -- 
(0.36,4.66281) -- 
(0.365,4.67141) -- 
(0.37,4.67995) -- 
(0.375,4.68845) -- 
(0.38,4.6969) -- 
(0.385,4.70529) -- 
(0.39,4.71364) -- 
(0.395,4.72194) -- 
(0.4,4.73019) -- 
(0.405,4.73839) -- 
(0.41,4.74654) -- 
(0.415,4.75464) -- 
(0.42,4.76269) -- 
(0.425,4.7707) -- 
(0.43,4.77866) -- 
(0.435,4.78656) -- 
(0.44,4.79442) -- 
(0.445,4.80224) -- 
(0.45,4.81) -- 
(0.455,4.81772) -- 
(0.46,4.82539) -- 
(0.465,4.83302) -- 
(0.47,4.84059) -- 
(0.475,4.84813) -- 
(0.48,4.85561) -- 
(0.485,4.86305) -- 
(0.49,4.87045) -- 
(0.495,4.8778) -- 
(0.5,4.8851) -- 
(0.505,4.89236) -- 
(0.51,4.89958) -- 
(0.515,4.90675) -- 
(0.52,4.91388) -- 
(0.525,4.92096) -- 
(0.53,4.928) -- 
(0.535,4.935) -- 
(0.54,4.94196) -- 
(0.545,4.94887) -- 
(0.55,4.95574) -- 
(0.555,4.96257) -- 
(0.56,4.96936) -- 
(0.565,4.97611) -- 
(0.57,4.98282) -- 
(0.575,4.98949) -- 
(0.58,4.99611) -- 
(0.585,5.0027) -- 
(0.59,5.00925) -- 
(0.595,5.01576) -- 
(0.6,5.02222) -- 
(0.605,5.02866) -- 
(0.61,5.03505) -- 
(0.615,5.0414) -- 
(0.62,5.04772) -- 
(0.625,5.054) -- 
(0.63,5.06024) -- 
(0.635,5.06644) -- 
(0.64,5.07261) -- 
(0.645,5.07874) -- 
(0.65,5.08484) -- 
(0.655,5.0909) -- 
(0.66,5.09692) -- 
(0.665,5.10291) -- 
(0.67,5.10886) -- 
(0.675,5.11478) -- 
(0.68,5.12067) -- 
(0.685,5.12652) -- 
(0.69,5.13234) -- 
(0.695,5.13812) -- 
(0.7,5.14387) -- 
(0.705,5.14958) -- 
(0.71,5.15527) -- 
(0.715,5.16092) -- 
(0.72,5.16654) -- 
(0.725,5.17213) -- 
(0.73,5.17768) -- 
(0.735,5.1832) -- 
(0.74,5.1887) -- 
(0.745,5.19416) -- 
(0.75,5.19959) -- 
(0.755,5.20499) -- 
(0.76,5.21035) -- 
(0.765,5.21569) -- 
(0.77,5.221) -- 
(0.775,5.22628) -- 
(0.78,5.23153) -- 
(0.785,5.23675) -- 
(0.79,5.24194) -- 
(0.795,5.24711) -- 
(0.8,5.25224) -- 
(0.805,5.25735) -- 
(0.81,5.26243) -- 
(0.815,5.26748) -- 
(0.82,5.2725) -- 
(0.825,5.27749) -- 
(0.83,5.28246) -- 
(0.835,5.2874) -- 
(0.84,5.29232) -- 
(0.845,5.2972) -- 
(0.85,5.30206) -- 
(0.855,5.3069) -- 
(0.86,5.31171) -- 
(0.865,5.31649) -- 
(0.87,5.32125) -- 
(0.875,5.32598) -- 
(0.88,5.33069) -- 
(0.885,5.33537) -- 
(0.89,5.34003) -- 
(0.895,5.34466) -- 
(0.9,5.34927) -- 
(0.905,5.35385) -- 
(0.91,5.35841) -- 
(0.915,5.36294) -- 
(0.92,5.36746) -- 
(0.925,5.37195) -- 
(0.93,5.37641) -- 
(0.935,5.38085) -- 
(0.94,5.38527) -- 
(0.945,5.38967) -- 
(0.95,5.39404) -- 
(0.955,5.39839) -- 
(0.96,5.40272) -- 
(0.965,5.40703) -- 
(0.97,5.41131) -- 
(0.975,5.41557) -- 
(0.98,5.41981) -- 
(0.985,5.42403) -- 
(0.99,5.42823) -- 
(0.995,5.43241) -- 
(1.,5.43656)
;

%% file: competitive-ratio-plot-data-gamma-1-2.tex
\draw[color=color5!60, thick]
(0.005,2.92338) --
(0.01,2.93262) --
(0.015,2.94195) --
(0.02,2.95136) --
(0.025,2.96086) --
(0.03,2.97044) --
(0.035,2.98011) --
(0.04,2.98986) --
(0.045,2.99969) --
(0.05,3.00961) --
(0.055,3.01961) --
(0.06,3.02968) --
(0.065,3.03984) --
(0.07,3.05006) --
(0.075,3.06036) --
(0.08,3.07072) --
(0.085,3.08113) --
(0.09,3.09159) --
(0.095,3.1021) --
(0.1,3.11264) --
(0.105,3.1232) --
(0.11,3.13379) --
(0.115,3.14439) --
(0.12,3.155) --
(0.125,3.16561) --
(0.13,3.17621) --
(0.135,3.18681) --
(0.14,3.19738) --
(0.145,3.20794) --
(0.15,3.21847) --
(0.155,3.22897) --
(0.16,3.23944) --
(0.165,3.24987) --
(0.17,3.26026) --
(0.175,3.27061) --
(0.18,3.28091) --
(0.185,3.29117) --
(0.19,3.30137) --
(0.195,3.31152) --
(0.2,3.32162) --
(0.205,3.33167) --
(0.21,3.34166) --
(0.215,3.35159) --
(0.22,3.36146) --
(0.225,3.37127) --
(0.23,3.38102) --
(0.235,3.39071) --
(0.24,3.40034) --
(0.245,3.40991) --
(0.25,3.41942) --
(0.255,3.42886) --
(0.26,3.43824) --
(0.265,3.44755) --
(0.27,3.4568) --
(0.275,3.46599) --
(0.28,3.47512) --
(0.285,3.48418) --
(0.29,3.49318) --
(0.295,3.50212) --
(0.3,3.51099) --
(0.305,3.5198) --
(0.31,3.52855) --
(0.315,3.53723) --
(0.32,3.54586) --
(0.325,3.55442) --
(0.33,3.56292) --
(0.335,3.57136) --
(0.34,3.57974) --
(0.345,3.58806) --
(0.35,3.59632) --
(0.355,3.60452) --
(0.36,3.61266) --
(0.365,3.62074) --
(0.37,3.62877) --
(0.375,3.63673) --
(0.38,3.64464) --
(0.385,3.6525) --
(0.39,3.66029) --
(0.395,3.66803) --
(0.4,3.67572) --
(0.405,3.68335) --
(0.41,3.69092) --
(0.415,3.69845) --
(0.42,3.70591) --
(0.425,3.71333) --
(0.43,3.72069) --
(0.435,3.728) --
(0.44,3.73526) --
(0.445,3.74247) --
(0.45,3.74962) --
(0.455,3.75673) --
(0.46,3.76378) --
(0.465,3.77079) --
(0.47,3.77775) --
(0.475,3.78466) --
(0.48,3.79152) --
(0.485,3.79833) --
(0.49,3.8051) --
(0.495,3.81181) --
(0.5,3.81849) --
(0.505,3.82511) --
(0.51,3.8317) --
(0.515,3.83823) --
(0.52,3.84472) --
(0.525,3.85117) --
(0.53,3.85758) --
(0.535,3.86394) --
(0.54,3.87025) --
(0.545,3.87653) --
(0.55,3.88276) --
(0.555,3.88895) --
(0.56,3.8951) --
(0.565,3.90121) --
(0.57,3.90728) --
(0.575,3.91331) --
(0.58,3.9193) --
(0.585,3.92525) --
(0.59,3.93115) --
(0.595,3.93703) --
(0.6,3.94286) --
(0.605,3.94865) --
(0.61,3.95441) --
(0.615,3.96013) --
(0.62,3.96581) --
(0.625,3.97146) --
(0.63,3.97707) --
(0.635,3.98264) --
(0.64,3.98818) --
(0.645,3.99368) --
(0.65,3.99915) --
(0.655,4.00458) --
(0.66,4.00998) --
(0.665,4.01535) --
(0.67,4.02068) --
(0.675,4.02598) --
(0.68,4.03124) --
(0.685,4.03647) --
(0.69,4.04167) --
(0.695,4.04684) --
(0.7,4.05198) --
(0.705,4.05708) --
(0.71,4.06215) --
(0.715,4.0672) --
(0.72,4.07221) --
(0.725,4.07719) --
(0.73,4.08214) --
(0.735,4.08706) --
(0.74,4.09195) --
(0.745,4.09681) --
(0.75,4.10164) --
(0.755,4.10644) --
(0.76,4.11122) --
(0.765,4.11596) --
(0.77,4.12068) --
(0.775,4.12537) --
(0.78,4.13004) --
(0.785,4.13467) --
(0.79,4.13928) --
(0.795,4.14386) --
(0.8,4.14841) --
(0.805,4.15294) --
(0.81,4.15744) --
(0.815,4.16192) --
(0.82,4.16637) --
(0.825,4.17079) --
(0.83,4.17519) --
(0.835,4.17956) --
(0.84,4.18391) --
(0.845,4.18824) --
(0.85,4.19254) --
(0.855,4.19681) --
(0.86,4.20106) --
(0.865,4.20529) --
(0.87,4.20949) --
(0.875,4.21367) --
(0.88,4.21783) --
(0.885,4.22196) --
(0.89,4.22607) --
(0.895,4.23016) --
(0.9,4.23423) --
(0.905,4.23827) --
(0.91,4.24229) --
(0.915,4.24629) --
(0.92,4.25027) --
(0.925,4.25422) --
(0.93,4.25816) --
(0.935,4.26207) --
(0.94,4.26596) --
(0.945,4.26983) --
(0.95,4.27368) --
(0.955,4.27751) --
(0.96,4.28132) --
(0.965,4.28511) --
(0.97,4.28887) --
(0.975,4.29262) --
(0.98,4.29635) --
(0.985,4.30006) --
(0.99,4.30375) --
(0.995,4.30742) --
(1.,4.31107);